\documentclass[a4paper,11pt]{article}
\pdfoutput=1 % if your are submitting a pdflatex (i.e. if you have
\usepackage{jheppub} % for details on the use of the package, please
\usepackage{amssymb}
\usepackage{graphicx}
\usepackage{ulem}
\usepackage{booktabs}
\usepackage{bm} \usepackage{siunitx}

\usepackage{bbold}
\usepackage{amsmath}
\newcommand*\diff{\mathop{}\!\mathrm{d}}
\newcommand{\isequiv}[1]{\underset{#1}{\simeq}}
\newcommand{\ftop}{t\bar{t}t\bar{t}}

\usepackage[dvipsnames]{xcolor}

\newcommand{\NLOQCD}{NLO\textsubscript{QCD}}
\newcommand{\aNNLOQCD}{aNNLO\textsubscript{QCD}}
\newcommand{\MSbar}{$\overline{\text{MS}}$}

\usepackage{graphicx}

\usepackage{makecell}
\usepackage{subcaption}

\title{NLO+NNLL predictions and theoretical uncertainties for four-top-quark production at the LHC}

\author[a]{Melissa van Beekveld,}
\author[b]{Anna Kulesza,}
\author[b]{Michele Lupattelli,}
\author[a]{Tommaso Saracco}

\affiliation[a]{Nikhef, Theory Group, Science Park 105, 1098 XG, Amsterdam, The Netherlands}
\affiliation[b]{Institute for Theoretical Physics, University of Münster,
Wilhelm-Klemm-Straße 9, \\ D-48149 Münster, Germany}

\emailAdd{mbeekvel@nikhef.nl}
\emailAdd{anna.kulesza@uni-muenster.de}
\emailAdd{michele.lupattelli@uni-muenster.de}
\emailAdd{tsaracco@nikhef.nl}

\abstract{
We present the first NLO+NNLL predictions for $pp \to t\bar{t}t\bar{t}$ production at the centre-of-mass energies of $13$ and $13.6$ TeV, combining NLO QCD and electroweak corrections with invariant-mass threshold resummation.
Our study covers both the total cross section and invariant-mass distribution of the $\ftop$ system, and includes a comprehensive assessment of theoretical uncertainties arising from various sources such as scale variations, PDFs, and the values of the strong coupling and the top-quark pole mass. We also investigate, for the first time for this process, the uncertainty associated with the choice of the top-quark mass renormalisation scheme.
Furthermore, we examine the uncertainty arising from subleading-logarithmic and power-suppressed contributions.

In comparison to NLO, the NLO+NNLL predictions show better perturbative stability, which is reflected in their reduced sensitivity to the choice of the central scale.
We further identify the top-quark mass renormalisation scheme as a significant source of theoretical uncertainty at NLO, whose impact is substantially reduced by including soft-gluon corrections.
}

\dedicated{\rm MS-TP-26-36, Nikhef 2026-019}

\begin{document}

\maketitle
\flushbottom

% =============================================
%
\section{Introduction}

\label{sec:introduction}
One of the rarest Standard Model (SM) processes ever measured at the Large Hadron Collider (LHC) is the simultaneous production of four top quarks, observed for the first time in 2023 by the ATLAS \cite{ATLAS:2018kxv, ATLAS:2020hpj, ATLAS:2021kqb, ATLAS:2023ajo} and CMS \cite{CMS:2019jsc, CMS:2019rvj, CMS:2023ftu} collaborations.
The very small cross section of $pp\to\ftop$, together with the presence of a high-mass final state, makes it a process of great interest.
It is sensitive to the top-quark Yukawa coupling~\cite{Cao:2016wib, Cao:2019ygh}, and can be used to constrain the Higgs boson width~\cite{ATLAS:2024mhs}. 
In addition, four-top-quark production can probe a wide range of beyond-the-SM (BSM) scenarios.
For example, such theories may predict an enhancement of the total production cross section~\cite{Darme:2018dvz,Toharia:2005gm,Craig:2016ygr,Dicus:1994bm,Farrar:1978xj,Beck:2015cga,Calvet:2012rk,Plehn:2008ae,Craig:2015jba, Abasov:2024mwk, Darme:2025leu}, or, in the context of effective field theories, this process is used to constrain the four-heavy-quark operator~\cite{Hartland:2019bjb,Ethier:2021bye,Aoude:2022deh,Zhang:2017mls,Aguilar-Saavedra:2018ksv,Banelli:2020iau,Darme:2021gtt}.  

Fixed-order SM predictions with stable top quarks are available at next-to-leading order (NLO) in QCD \cite{Bevilacqua:2012em, Alwall:2014hca, Maltoni:2015ena}.
The complete NLO predictions, including the electroweak (EW) corrections, are available too~\cite{Frederix:2017wme}.
NLO predictions have also been obtained for $tttW$ production, which constitutes the dominant three-top-quark production mode and contaminates experimental selections targeting four-top-quark production~\cite{Durieux:2026kus}. 
Top-quark decays in $t\bar{t}t\bar{t}$ have been included for the first time at leading order (LO) in the $1-$lepton+jets channel~\cite{Jezo:2021smh} within the \textsc{Powheg} framework~\cite{Nason:2004rx, Alioli:2010xd}.
More recently, top-quark decays have been studied at NLO accuracy in narrow-width approximation calculations in the four- and three-lepton channels~\cite{Dimitrakopoulos:2024qib, Dimitrakopoulos:2024yjm, Alsairafi:2025rjd}.

Predictions with stable top quarks can be improved using soft-gluon resummation, which accounts for all-order logarithmic corrections in QCD in the soft-gluon emission limit.
Threshold resummation has been successfully applied to several processes involving top quarks, such as $t\bar{t}$ \cite{Kidonakis:1997gm,Bonciani:1998vc,Kidonakis:2001nj, Czakon:2009zw,Beneke:2009rj,Ahrens:2010zv,Cacciari:2011hy,Beneke:2011mq,Czakon:2018nun} and $t\bar{t}H/Z/W^{\pm}$ \cite{ Kulesza:2015vda, Kulesza:2016vnq, Kulesza:2017ukk, Kulesza:2018tqz, Kulesza:2020nfh, vanBeekveld:2020cat, Li:2014ula, Broggio:2015lya, Broggio:2016zgg, Broggio:2016lfj, Broggio:2017kzi, Broggio:2019ewu} production.
More recently, soft-gluon resummation for the $pp\rightarrow \ftop$ process has been carried out at improved next-to-leading logarithmic accuracy (NLL$'$), both in the absolute-mass~\cite{vanBeekveld:2022hty} and invariant-mass~\cite{vanBeekveld:2025ghw} threshold formalisms.
In particular, for LHC Run 2, Ref.~\cite{vanBeekveld:2025ghw} predicts a total cross section between $10$ and $10.5$~fb with scale-variation uncertainties of $\mathcal{O}(20\%)$;
exact numbers depend on the choice of the central scale.

On the experimental side, using Run 2 data, the ATLAS collaboration measured a total cross section of $22.5^{+4.7}_{-4.3}\text{(stat)}^{+4.6}_{-3.4}\text{(syst)}$ fb~\cite{ATLAS:2023ajo}, having a combined uncertainty of $29\%$, while the measurement from CMS reads $17.7^{+3.7}_{-3.5}\text{(stat)}^{+2.3}_{-1.9}\text{(syst)}$ fb~\cite{CMS:2023ftu}, with a combined uncertainty of $25\%$.
Theoretical predictions lie below the measured total cross section\footnote{It is worth noting that three-top-quark production also contributes to experimental selections targeting four-top-quark production.
A recent study claims that a consistent combined prediction for the two processes yields an inclusive cross section of $\mathcal{O}(10\%)$ larger than that for on-shell NLO $\ftop$ production alone~\cite{Durieux:2026kus}.}
and this discrepancy has already motivated searches and interpretations within the context of BSM physics~\cite{CMS:2026zfh,ATLAS:2026kdx}.
Nevertheless, theory and experiment remain consistent within their uncertainties, which are still quite sizeable on both sides.
With the High-Luminosity upgrade of the LHC (HL-LHC), much higher statistics will be available.
Correspondingly, experimental uncertainties for $\ftop$ production are expected to reduce significantly, 
down to~$6\%$ according to the latest projections~\cite{ATLAS:2025eii}. 
Therefore, developments are needed from the theory side to match this level of accuracy.
At the same time, it is also critical to have a reliable estimate of the theoretical uncertainties. 
To this end, we extend here the precision of the theoretical predictions for $pp\to\ftop$ by matching the full NLO calculation to soft-gluon resummation at next-to-next-to-leading logarithmic accuracy (NNLL), i.e.~providing results at NLO+NNLL accuracy.
We also perform a detailed study of the theoretical uncertainties, with the aim of identifying the dominant sources and highlighting the most important directions for future theoretical improvements.

The paper is organised as follows. In Sec.~\ref{sec:theory}, we present the theoretical framework.
Sec.~\ref{sec:uncertainties} is dedicated to an analysis of the sources of theoretical uncertainty entering our calculation.
In Sec.~\ref{sec:results}, we show numerical predictions for the total cross section and the invariant-mass distribution, together with an assessment of the impact of the uncertainties.
Finally, we summarise our findings in Sec.~\ref{sec:conclusions}.
In App.~\ref{sec:mellin} technical details on Mellin transforms are given.
In App.~\ref{sec:sad} we review formulae for the soft anomalous dimensions up to two loops, and discuss the presence of Coulomb singularities.
App.~\ref{sec:suppl-res} contains additional numerical results not shown in the main text of this paper.

\section{Theoretical framework}
\label{sec:theory}
\subsection{Invariant-mass threshold resummation}
Invariant-mass threshold resummation \cite{Sterman:1986aj,Kidonakis:1996aq,Kidonakis:1997gm} improves the description of the invariant-mass distribution of a final state by including the effect of soft-gluon emissions to all orders in perturbation theory.
These soft gluons are produced in the threshold limit, where the available initial state energy is very close to the invariant mass of the final state.
Therefore, in this framework the partonic threshold variable
\begin{equation}
    \hat{\rho} = \frac{Q^2}{\hat{s}},
\end{equation}
is introduced, with $\hat{s}$ the partonic initial state energy squared and $Q^2 = ( p_{t_1} + p_{t_2} + p_{\bar{t}_1} + p_{\bar{t}_2})^2$ the invariant-mass squared of the final state.
The threshold limit corresponds to $\hat{\rho} \rightarrow 1$.
The cancellations of IR singularities between real and virtual corrections leave behind, for the invariant-mass distribution, finite terms proportional to \cite{Altarelli:1979ub,Sterman:1986aj,Catani:1989ne}
\begin{equation}
    \label{eq:large_logs}
    \alpha_s^n \left[ \frac{\log^m (1-\hat{\rho})}{1-\hat{\rho}} \right]_+, \quad m \le 2n - 1,
\end{equation}
where $\alpha_s\equiv\alpha_s(\mu_R^2)$ is the strong coupling constant evaluated at the renormalisation scale $\mu_R$, and $[\,\dots\,]_+$ indicates the plus distribution.
These terms are generally small because of the $\alpha_s^n$ factor.
However, in the threshold limit the plus distributions become large and are no longer suppressed by factors of $\alpha_s^n$.
Invariant-mass threshold resummation allows to correctly include these terms to all orders in the calculation.
In the following, we highlight the features of this formalism in direct QCD.

In this work, we are interested in computing the hadronic invariant-mass distribution $\diff\sigma_{\ftop}/\diff Q$, as well as the total cross section $\sigma_{\ftop}$. The invariant-mass distribution is written in terms of the convolution of its partonic counterpart with the parton distribution functions (PDFs) $f_i$, 
\begin{equation} \label{eq:hadxsec}
    \frac{\diff\sigma_{\ftop}(\rho)}{\diff Q} = \sum_{i,j}\int \diff x_1 \diff x_2 \diff\hat\rho \,\delta\left(\hat\rho-\frac{\rho}{x_1 x_2} \right) f_{i}(x_1)f_{j}(x_2) \, \frac{\diff\sigma_{ij\to \ftop}(\hat\rho)}{{\diff Q}}\;,
\end{equation}
where $\rho = Q^2/S$ is the hadronic threshold variable, $S$ the collider energy squared, and $x_i$ are the hadron momentum fractions carried by the incoming partons.
The sum over ${i,j}$ runs over the partonic channels, which are, at Born level, $q\bar{q}$ and $gg$.

In the threshold limit, the soft emissions factorise from the hard off-shell dynamics at the matrix element level to all orders \cite{Sterman:1986aj,Catani:1989ne,Contopanagos:1996nh,Kidonakis:1998nf}.
On the other hand, the factorisation of the phase space is only achieved in  Mellin space.
Therefore, we perform a Mellin transform of the differential cross section with respect to the hadronic threshold variable~$\rho$, 
\begin{equation}
    \frac{\diff\tilde{\sigma}_{\ftop}(N)}{\diff Q}=\int_0^1 \diff\rho\, \rho^{N-1}\,\frac{\diff\sigma_{\ftop}(\rho)}{\diff Q}\;,
\end{equation}
where $N$ is the Mellin moment.
The plus distributions of Eq.~\eqref{eq:large_logs} are mapped into logarithms of $N$, or more specifically, logarithms of $\bar{N} = N e^{\gamma_E}$ \cite{Catani:1989ne,Catani:2003zt}.
For completeness, the corresponding Mellin transforms are reported in App.~\ref{sec:mellin}.
The limit $N\rightarrow \infty$ isolates the threshold limit $\hat{\rho} \rightarrow 1$.
In this limit, it is customary to neglect $\mathcal{O}(1/N)$ contributions arising from the Mellin transforms.
This operation defines the leading-power (LP) approximation. 
The factorised form of the resummed differential cross section in Mellin space reads
\begin{equation}
    \frac{\diff\tilde{\sigma}_{\ftop}^{\text{res}}(N)}{\diff Q} =
    \sum_{i,j}\tilde{f}_i(N+1)\tilde{f}_j(N+1) \frac{\diff\tilde{\sigma}_{ij\to\ftop}^{\text{res}}(N)}{\diff Q} \; ,
\end{equation}
where $\tilde{f}_i(N)=\int_0^1 \diff x \, x^{N-1} f_i(x)$ are the Mellin transforms of the PDFs, and
\begin{equation} \label{eq:xsec_factorisation}
    \frac{ \diff\tilde{\sigma}_{ij\to\ftop}^{\text{res}}(N)}{\diff Q} =  \;\text{Tr}\left[\textbf{H}_{ij\to\ftop}\;{\bar{\textbf{S}}_{ij\to\ftop}}(N+1) \right]\,\Delta_i(N+1)\Delta_j(N+1)\; ,
\end{equation}
is the Mellin transform of the partonic differential cross section.
The hard function is denoted by $\textbf{H}$.
It describes the hard interaction and is therefore free of logarithmic enhancements.
Wide-angle soft-gluon emissions are taken into account in the soft function $\bar{\textbf{S}}$, while collinear and soft-collinear radiation is described by the two initial-state jet functions $\Delta_i$.
To avoid double counting the soft-collinear region both in the soft function and in the collinear functions, we have subtracted the eikonal jet functions $J_i^\text{eik}$, i.e. $\bar{\textbf{S}} \equiv \textbf{S}/(J_1^\text{eik} J_2^\text{eik})$. 
The soft and the hard functions are matrices in colour space.
For $pp\to\ftop$, the colour space for the  $q\bar{q}$ channel is $6$-dimensional, while for the $gg$ channel it is $14$-dimensional~\cite{vanBeekveld:2022hty}.
The hard function is finite in four dimensions and can be written in terms of the perturbative series
\begin{equation}
    \label{eq:hard-function}
    \textbf{H} = \textbf{H}^{(0)} + \frac{\alpha_s}{\pi} \textbf{H}^{(1)} + \mathcal{O}(\alpha_s^2)\;,
\end{equation}
where at NNLL accuracy, we need up to the $\textbf{H}^{(1)}$ term. The Born-level contribution $\textbf{H}^{(0)}$ is constructed from tree-level colour-decomposed amplitudes and $\textbf{H}^{(1)}=\textbf{V}^{(1)} + \textbf{C}^{(1)}$ contains one-loop virtual corrections in $\textbf{V}^{(1)}$, as well as $N$-independent contributions not included by the exponentiation in $\textbf{C}^{(1)}$. 

The logarithmically-enhanced terms are resummed by solving the renormalisation group equation (RGE) for the partonic cross section \cite{Kidonakis:1997gm}.
This yields RGEs for the soft and jet functions entering Eq.~\eqref{eq:xsec_factorisation}.
Specifically, the solution to the RGE for the jet function is~\cite{Contopanagos:1996nh, Catani:1996yz}
\begin{equation} \label{eq:collinearfunctions}
    \Delta_i(N) = \exp \left\{ \frac{1}{\alpha_s}g^{(1)}(\lambda) + g^{(2)}(\lambda) + \alpha_s g^{(3)}(\lambda) + ... \right\}\;,
\end{equation}
where $\lambda = \alpha_s b_0 \log \bar{N}$, and at NNLL accuracy we need up to $g^{(3)}(\lambda)$.  Explicit expressions can be found, e.g., in Refs.~\cite{Catani:2003zt, vanBeekveld:2019cks}.

The RGE for the soft function can be solved in terms of \cite{Contopanagos:1996nh, Kidonakis:1997gm, Kidonakis:1998nf, Kidonakis:1998bk}
\begin{equation}
\label{eq:soft_f_ev}
    {\textbf{S}} = \bar{\textbf{U}} \,\tilde{{\textbf{S}}} \,\textbf{U} \;,
\end{equation}
where the solution ${\textbf{S}} = {\textbf{S}}(\mu_R)$ is evaluated at the renormalisation scale $\mu_R$, $\tilde{{\textbf{S}}} = \tilde{{\textbf{S}}}(Q/\bar{N})$ is a boundary condition corresponding to the soft function evaluated at the soft scale $Q/\bar{N}$, while $\textbf{U}$ and $\bar{\textbf{U}}$ are the soft-evolution matrices. The boundary condition $\tilde{{\textbf{S}}}$ can be expanded perturbatively in powers of $\alpha_s$ 
\begin{equation}
    \label{eq:soft-function}
    \tilde{{\textbf{S}}} = \tilde{{\textbf{S}}}^{(0)} + \frac{\alpha_s(Q^2/\bar{N}^2)}{\pi}\, \tilde{{\textbf{S}}}^{(1)} + \mathcal{O}(\alpha_s^2)
=\tilde{{\textbf{S}}}^{(0)} + \frac{\alpha_s}{\pi}\frac{1}{1-2\lambda}\, \tilde{{\textbf{S}}}^{(1)} + \mathcal{O}(\alpha_s^2)\;.
\end{equation}
The elements of $\tilde{{\textbf{S}}}^{(0)}$ are given by the colour trace of $c_I c_J^\dagger$, where $c_I$ and $c_J$ denote colour-basis vectors. At NNLL, the one-loop contribution $\tilde{{\textbf{S}}}^{(1)}$ is needed, and it is calculated analytically from real eikonal emissions \cite{vanBeekveld:2025ghw,Korchemsky:1993uz, Catani:1996vz, Ahrens:2010zv, Lyubovitskij:2021ges}.
The soft evolution matrix $\textbf{U}$ is defined in terms of a path-ordered exponential \cite{Kidonakis:1998nf}, 
\begin{equation}
\label{eq:softevolutionmatrix} 
    \textbf{U}=\mathcal{P}\exp \left[\frac12 \int_{\mu_R^2}^{Q^2/\bar{N}^2} \frac{\diff \mu^2}{\mu^2} \,\mathbf{\Gamma}\left(\alpha_s(\mu^2)\right) \right]\,,
\end{equation}
while $\bar{\textbf{U}}$ in terms of an anti-path-ordered exponential. 
The matrix ${\bf\Gamma}$ denotes the soft anomalous dimension and is included up to two loops,
\begin{equation} \label{eq:SADexpansion}
    \mathbf{\Gamma}\left(\alpha_s(\mu^2)\right) =  \frac{\alpha_s(\mu^2)}{\pi}\, {\bf\Gamma}^{(1)} + \left(\frac{\alpha_s(\mu^2)}{\pi}\right)^2 {\bf\Gamma}^{(2)} + \mathcal{O}(\alpha_s^3)\;.
\end{equation}
The coefficients ${\bf\Gamma}^{(1)}$ and ${\bf\Gamma}^{(2)}$ can be determined perturbatively from the ultraviolet (UV) poles of the corresponding one-loop \cite{Kidonakis:1997gm, Kidonakis:1998nf} and two-loop \cite{Becher:2009kw,Ferroglia:2009ep,Ferroglia:2009ii} eikonal contributions, respectively.
The soft anomalous dimension appears in the exponent of the path-ordered exponential of Eq.~\eqref{eq:softevolutionmatrix}.
The path-ordered exponential can be reduced to an ordinary exponential if the soft anomalous dimension is diagonal.
This can be achieved by finding an appropriate diagonalisation matrix on a phase-space point basis.
At NLL, the soft anomalous dimension matrix consists of only the one-loop term ${\bf\Gamma}^{(1)}$.
Therefore, at this precision it is always possible to find a matrix ${\bf R}$ that diagonalises the soft anomalous dimension.
At NNLL the situation gets more complicated, because it is not possible to diagonalise simultaneously ${\bf\Gamma}^{(1)}$ and ${\bf\Gamma}^{(2)}$.
To circumvent this complication, we follow the technique outlined in, e.g., Refs.~\cite{Buras:1979yt, Ahrens:2010zv, Kulesza:2017ukk}, where a basis in which the one-loop soft anomalous dimension is diagonal is first found, ${\bf\Gamma}^{(1)}_R = {\bf R}^{-1}{\bf\Gamma}^{(1)}{\bf R} = {\rm diag}(\gamma_1,...,\gamma_n)$, and eventually the following form for the soft evolution matrix in this basis is obtained
\begin{equation} \label{eq:UR_def}
    \mathbf{U}_R =\left(\mathbf{1}+\frac{\alpha_{\mathrm{s}}}{\pi(1-2\lambda)}\mathbf{K}\right)
{\bf U}^{(1)}_R
\left(\mathbf{1}-\frac{\alpha_{\mathrm{s}}}{\pi}\, \mathbf{K}\right)\,.
\end{equation}
The one-loop soft evolution matrix ${\bf U}^{(1)}_R$ is given by
\begin{equation}
    {\bf U}^{(1)}_R = {\rm exp}\left\{g_s(\lambda)\, {\bf\Gamma}^{(1)}_R\right\}\,,
\end{equation}
where the soft coefficient $g_s(\lambda)$ is obtained by solving the integral in Eq.~\eqref{eq:softevolutionmatrix} at NNLL accuracy,\footnote{Solving the integral of Eq.~\eqref{eq:softevolutionmatrix} at NNLL accuracy produces also an $N$-independent contribution, which, in our implementation, is expanded up to $\mathcal{O}(\alpha_s)$ and accounted for in $\textbf{H}^{(1)}$.}
\begin{equation} \label{eq:gsfactor}
    g_s (\lambda)= \frac{1}{2 \pi b_0} \left\{  \log(1-2\lambda) + \alpha_s \left[   \frac{b_1}{b_0} \frac{ \log(1-2\lambda)}{ 1-2\lambda}
+ \, b_0 \log\left( \frac{Q^2}{\mu_R^2} \right) \frac{2\lambda}{1-2\lambda} \right] \right\}\,,
\end{equation}
with $b_0$ and $b_1$ the coefficients of the QCD beta function, see e.g.~\cite{Catani:1996yz}.
The colour-space matrix ${\bf K}$ has matrix elements given by
\begin{equation}
\label{eq:Kdef}
{\bf K}_{IJ}=\boldsymbol{\delta}_{IJ}\,{\gamma}_{I}\,\frac{b_1}{2b_0^2}-\frac{\left(\mathbf{\Gamma}^{(2)}_R\right)_{IJ}}{2\pi b_0+\gamma_{I}-\gamma_{J}}\,.
\end{equation}

To obtain physical predictions in momentum space, we perform the inverse Mellin transform 
\begin{equation}
\label{eq:had_res_diff_xs}
    \frac{\diff \sigma^{\text{NNLL}}_{\ftop}(\rho)}{\diff Q}=\sum_{i,j}\int_{\mathcal{C}_\text{MP}}\frac{\diff N}{2\pi i}\, \rho^{-N} \tilde{f}_i(N+1)\tilde{f}_j(N+1) \,\frac{\diff \tilde{\sigma}^{\text{NNLL}}_{ij\to \ftop}(N)}{\diff Q}\;,
\end{equation}
and we use the Minimal Prescription (MP) method~\cite{Catani:1996yz}:
the integral is calculated numerically, parametrising the contour $\mathcal{C}_\text{MP}$ as $N=C_{MP}+y e^{i\phi_{MP}}$ with $y\in (-\infty,\infty)$.

To further improve the accuracy of the result, we match the NNLL prediction to the exact NLO result. The general formula for additive matching is given by
\begin{equation} \label{eq:matching}
    \diff \sigma^{\text{NLO}+\text{NNLL}}=\diff\sigma^{\text{NLO}} + \left[\diff\sigma^{\text{NNLL}}-\diff\sigma^{\text{NNLL}}|_{\text{NLO}}\right]\,,
\end{equation}
where $\diff\sigma^{\text{NNLL}}|_{\text{NLO}}$ indicates the expansion of the NNLL-resummed cross section at NLO in $\alpha_s$, needed to avoid double counting.

%%%%%%%%%%%%%%%%%%%%%%%%%%%%%%%%%%%%%%%%%%%%%%%%

\subsection{Details of the NNLL calculation}
We dedicate this subsection to discussing some specific aspects of our implementation of invariant-mass threshold resummation at NNLL accuracy.

\subsubsection{Implementation of the NNLL expression}\label{sec:nnll-accuracy}

As written, the expression of Eq.~\eqref{eq:xsec_factorisation} includes terms that are beyond NNLL accuracy, and we are free to include or discard such terms. 
In our approach, we choose to truncate the product of $\textbf{H} \, \bar{\textbf{S}}$ at relative $\mathcal{O}(\alpha_s)$, which means that higher-order cross terms that appear, such as those containing $\alpha_s^2 \,\textbf{H}^{(1)} \tilde{\textbf{S}}^{(1)}$, are explicitly set to zero. 
For our central NNLL-accurate results, we use the following expression
\begin{equation}
\label{eq:used}
    \frac{ \diff\tilde{\sigma}_{ij\to\ftop}^{\text{NNLL}}(N)}{\diff Q} =
    \text{Tr} \left[ {\bf M}_{H\bar{S},ij}(N+1) \right] \,\Delta_i(N+1)\Delta_j(N+1)\, ,
\end{equation}
where\footnote{The eikonal jet functions are consistently subtracted from the soft function in the following definition, as discussed below Eq.~\eqref{eq:xsec_factorisation}.
For notational simplicity, however, we use the expression for $\mathbf{S}$ rather than $\bar{\mathbf{S}}$ on the right-hand side.}
\begin{align}
    \label{eq:HUSU_def}
    {\bf M}_{H\bar{S}} & \equiv {\bf H} \bar{{\bf U}} \tilde{{\bf S}} {\bf U} \bigr|_{\text{NNLL}} \\
    \nonumber
    & = {\bf H}^{(0)} \bar{{\bf U}}^{(1)} \tilde{{\bf S}}^{(0)} {\bf U}^{(1)}
    + \frac{\alpha_s}{\pi} {\bf H}^{(1)} \bar{{\bf U}}^{(1)} \tilde{{\bf S}}^{(0)} {\bf U}^{(1)}
    - \frac{\alpha_s}{\pi} {\bf H}^{(0)} {\bf K}^\dagger \bar{{\bf U}}^{(1)} \tilde{{\bf S}}^{(0)} {\bf U}^{(1)} \\
    & \quad  - \frac{\alpha_s}{\pi} {\bf H}^{(0)} \bar{{\bf U}}^{(1)} \tilde{{\bf S}}^{(0)} {\bf U}^{(1)} {\bf K}
    + \frac{\alpha_s}{\pi(1-2\lambda)} {\bf H}^{(0)} \bar{{\bf U}}^{(1)} \left( {\bf K}^\dagger \tilde{{\bf S}}^{(0)} + \tilde{{\bf S}}^{(1)} + \tilde{{\bf S}}^{(0)} {\bf K} \right) {\bf U}^{(1)} \, .\nonumber
\end{align}
We consider the difference between Eq.~\eqref{eq:used} and the result obtained when keeping all cross terms, Eq.~\eqref{eq:xsec_factorisation}, as part of our theoretical uncertainty, as will be discussed in Sec.~\ref{sec:uncertainties}.

%%%%%%%%%%%%%%%%%%%%%%%%%%%%%%%%%%%%%%%%%%%%%%%%
\subsubsection{Coulomb singularities}
\label{sec:coul}
When two (or more) of the final-state top quarks are produced with a vanishing relative velocity, the exchange of Coulomb gluons between them generates terms that diverge~\cite{Fadin:1990wx,Catani:1996dj,Beneke:2010da}. These Coulomb corrections can be factorised from the hard and soft functions in the non-relativistic QCD (NRQCD) framework and resummed, as shown for the case of pair production of heavy coloured particles~\cite{Beneke:2010da}. The resummation of Coulomb corrections for the four-top production process is beyond the scope of this work.
Instead, they only enter the predictions at fixed order, either through matching to full NLO or in the hard function~$\mathbf{H}$.

The singularities that appear in the Coulomb limit are also present in the computation of the soft anomalous dimension.
Their presence is a consequence of the derivation of expressions for the soft anomalous dimensions for a fixed kinematic configuration away from threshold, hence they already appear in $\mathbf{\Gamma}^{(1)}$, i.e.\ at NLL. 
As the soft anomalous dimensions are calculated from the UV poles of the amplitude, this corresponds to taking the limit $\epsilon=2-d/2\to0$ first, with $d$ the number of spacetime dimensions, before taking the limit of zero velocity.
However, as pointed out in Ref.~\cite{Beneke:2009rj}, these limits do not commute.
In the NRQCD framework the limits are taken in the opposite order, and the soft anomalous dimension remains regular in the Coulomb limit.

As discussed e.g.\ in Ref.~\cite{vanBeekveld:2025ghw}, in the Coulomb limit the finite part of the soft anomalous dimension describes soft gluons that cannot resolve two heavy quarks with zero relative velocity. Therefore, the soft gluons couple only to the total colour charge of the two heavy quarks~\cite{Bonciani:1998vc,Beneke:2009rj,Czakon:2009zw}.
In practical terms, the pair is seen by the soft gluons as a single particle in the tensor-product representation, and ${\bf\Gamma}$ reduces to the soft anomalous dimension of an effective process with one fewer final-state particle, both at one and two loops.
Our numerical implementation uses a parameter $\delta$ (see Eq.~\eqref{eq:cuspmass2reg}) to control the handover between the full four-particle expression of the soft anomalous dimension and the reduced one. 
This extends the approach used for NLL$'$  calculations in Ref.~\cite{vanBeekveld:2025ghw}.
Further details are given in App.~\ref{sec:sad}.

\section{Theoretical uncertainties}
\label{sec:uncertainties}
Four-top-quark production is a rare process with potential sensitivity to new physics, making a reliable assessment of the theoretical uncertainties crucial. 
This is particularly relevant given that, although current experimental measurements are consistent with the SM, their central values lie above theoretical expectations. 
We therefore complement our NLO+NNLL calculation with a detailed assessment of the various sources of theoretical uncertainty.
We consider uncertainties arising from scale variation (Sec.~\ref{sec:scale}), variations in the input of the calculation (such as the PDFs, $\alpha_s$, and $m_t$, Sec.~\ref{sec:input}), the mass scheme of the top quark (Sec.~\ref{sec:mt_ren}), and the resummation procedure (Sec.~\ref{sec:sources-resum}).

Here, we do not consider the difference between absolute-mass and invariant-mass threshold resummation as part of our error budget.
This comparison was performed at NLO+NLL$'$ in Ref.~\cite{vanBeekveld:2025ghw}, with the conclusion that invariant-mass threshold resummation is preferable for this process, given that the peak of the invariant-mass distribution of the $\ftop$ system lies well above the absolute production threshold.%
\footnote{Moreover, of the two resummation approaches, only invariant-mass threshold resummation allows us to obtain resummed predictions for $\diff\sigma/\diff Q$.}
Off-shell effects are not investigated because they are expected to be small~\cite{Dimitrakopoulos:2024qib}.
The multiplicative approach to estimating corrections from missing higher-order EW contributions was shown in Ref.~\cite{Frederix:2017wme} to introduce uncontrolled terms.
In view of this, and given that EW uncertainties are expected to be subleading compared with the other sources considered in this work, we do not assign an uncertainty to missing higher-order EW corrections.
Finally, we have confirmed that the dependence of the result on the choice of the MP contour, Eq.~\eqref{eq:had_res_diff_xs}, and on the choice of the parameter $\delta$ (see Sec.~\ref{sec:coul}) that controls the transition between the full and reduced soft anomalous dimension is numerically negligible.\footnote{The differences are within the Monte Carlo integration error, which is below $0.1\%$.}
%=======================================
\subsection{Estimate of missing higher orders through scale variation}
\label{sec:scale}
%=======================================
For the central prediction, the renormalisation and factorisation scales, $\mu_R$ and $\mu_F$, are set to a common value $\mu_0$.
A typical way to estimate the uncertainty associated with missing higher-order perturbative corrections is to employ the conventional \textit{7-point scale variation} procedure.
Specifically, the scales are varied in the range
\begin{equation}
	\label{eq:7-pt-var}
	\biggl( \frac{\mu_R}{\mu_0}, \frac{\mu_F}{\mu_0} \biggr) \in \bigl\{ (0.5,0.5), (0.5,1), (1,0.5), (1,1), (1,2), (2,1), (2,2) \bigr\}.
\end{equation}
For each point, the cross section is evaluated.
The scale uncertainty is then obtained from the envelope of the resulting predictions, with the minimum and maximum values defining the lower and upper bounds, respectively.

\subsection{Input uncertainties}
\label{sec:input}
The \textit{input uncertainties} reflect the sensitivity of the predictions to the choice of the inputs of the calculation.
In particular, here we consider the PDF uncertainty and the uncertainties associated with the values of $\alpha_s$ and the top-quark pole mass.
%=======================================
\subsection*{PDF uncertainty}\label{sec:pdf}
%=======================================
In the calculation presented in this work we use the recommended PDF4LHC21 PDF set~\cite{PDF4LHCWorkingGroup:2022cjn} in its Hessian representation.
Therefore, to compute the uncertainty associated with this PDF set, we use the symmetric Hessian prescription~\cite{Alekhin:2011sk}.
The matching~(Eq.~\eqref{eq:matching}) is consistently performed for each member of the PDF set.

%=======================================
\subsection*{Uncertainty related to the value of $\alpha_s$}\label{sec:aS}
%=======================================
The PDF4LHC21 PDF set is based on the central value and uncertainty $\alpha_s(M_Z^2) = 0.1180 \pm 0.0010$ at the $68\%$ confidence level~\cite{PDF4LHCWorkingGroup:2022cjn}.
Therefore, we use the PDF set variant which includes the central fits for variations of $\alpha_s(M_Z^2)$, i.e.\ PDF4LHC21\_40\_pdfas.
The last two members of the set use a value of $\alpha_s(M_Z^2)=0.117$ and $\alpha_s(M_Z^2)=0.119$, respectively.
Those values are consistently used to compute also the respective partonic cross sections, both for the fixed-order part and the resummation corrections.
Following the prescription of Ref.~\cite{PDF4LHCWorkingGroup:2022cjn}, the uncertainty associated with $\alpha_s$ is computed as
\begin{equation}
    \delta_{\alpha_s} = \frac{\diff\sigma(\alpha_s=0.119) - \diff\sigma(\alpha_s=0.117)}{2},
\end{equation}
which corresponds to the linear propagation of the $0.001$ uncertainty on $\alpha_s$.

%=======================================
\subsection*{Uncertainty related to the value of the top-quark pole mass}\label{sec:mt}
%=======================================
We vary the value of the top-quark pole mass by $\pm 1$ GeV with respect to the nominal value of $m_t = 172.5$~GeV, following the prescription adopted in Ref.~\cite{Balsach:2025jcw}.
The top-Yukawa coupling is varied accordingly.
We estimate the uncertainty related to the value of $m_t$ by taking the envelope of the three predictions $\diff\sigma(m_t = 171.5\text{ GeV})$, $\diff\sigma(m_t = 172.5\text{ GeV})$ and $\diff\sigma(m_t = 173.5\text{ GeV})$.

%=======================================
\subsection{Top-quark mass renormalisation scheme dependence}\label{sec:mt_ren}
%=======================================
Theoretical predictions for $\ftop$ production have been computed so far using the pole renormalisation scheme for the top-quark mass.
However, other mass renormalisation procedures, such as the $\overline{\text{MS}}$ scheme, can be used.
Previous studies have compared predictions obtained using the pole and $\overline{\text{MS}}$ definitions of the top-quark mass in $t\bar{t}$~\cite{Langenfeld:2009wd,Ahrens:2011px,Dowling:2013baa,Catani:2020tko,Garzelli:2020fmd} and $t\bar{t}H$~\cite{Saibel:2021krs} production.
We perform this comparison for the first time in $\ftop$ production at NLO and aNNLO (approximate NNLO) accuracies.
The aNNLO prediction is obtained by expanding the NNLL resummation formula in Mellin space and retaining only the relative $\mathcal{O}(\alpha_s^2)$ contributions.
These contributions are then transformed back to momentum space via a numerical inverse Mellin transform and added to the exact NLO result.
The aNNLO calculation is used to estimate the impact of the mass renormalisation scheme dependence on the NLO+NNLL prediction.
This is supported by the observation that retaining only the relative $\mathcal{O}(\alpha_s^2)$ term of the NNLL-resummed correction beyond NLO reproduces the pole-scheme NLO+NNLL prediction reasonably well (see App.~\ref{sec:suppl-res}, Tab.~\ref{tab:nnll-aNNLO-13p6TeV}).
This is furthermore motivated by the strategy adopted in Ref.~\cite{Ahrens:2011px} for $t\bar{t}$ production.
We use the expressions of Ref.~\cite{Catani:2020tko} to  calculate the $\overline{\text{MS}}$ cross section, and we compute the derivatives with respect to the top-quark mass, appearing in those expressions, following the method of Ref.~\cite{Saibel:2021krs}.
In the \MSbar{} scheme, the renormalised top-quark mass $m_t(\mu_m)$ depends on the mass renormalisation scale $\mu_m$.
Moreover, the mass parameter $\overline{m}_t$, defined as $m_t(\overline{m}_t) = \overline{m}_t$, is introduced.
Following a similar approach to the one adopted in Ref.~\cite{H:2026ksi}, we estimate the uncertainty associated with the mass-scheme dependence by taking the envelope over four predictions: one obtained in the pole scheme, and the other three obtained in the \MSbar{} scheme, corresponding to mass renormalisation scale choices $\mu_m = \overline{m}_t$, $2\overline{m}_t$ and $\overline{m}_t/2$.

We note that EW corrections are not included in the NLO calculation used for this uncertainty estimate.
Since the analysis requires calculations for several values of the top-quark mass~\cite{Saibel:2021krs}, their inclusion would be computationally extremely demanding.
We therefore estimate the mass-scheme dependence of the full NLO prediction by applying the relative uncertainty obtained from the NLO QCD calculation.
For the NLO+NNLL prediction, we follow the same procedure using the aNNLO relative uncertainty.

Given its relevance as a source of theoretical uncertainty and considering that such a study has not previously been performed for $t\bar{t}t\bar{t}$ production, we further investigate the differences between the pole and $\overline{\text{MS}}$ schemes in Sec.~\ref{sec:pole-msbar}.

%=======================================
\subsection{Sources of resummation uncertainty}
\label{sec:sources-resum}
%=======================================
Here, we define the resummation-specific sources of theoretical uncertainty considered in our analysis.
Since they are designed to probe different classes of subleading contributions, we treat them as independent and combine them in quadrature to define the \textit{resummation uncertainty}.

%=======================================
\subsection*{Impact of terms formally beyond NNLL}\label{sec:full}
%=======================================
For our central NNLL-accurate prediction, we use Eq.~\eqref{eq:used}, obtained from Eq.~\eqref{eq:xsec_factorisation} by discarding terms that are formally beyond NNLL accuracy.
As an alternative prescription, we retain these terms and denote the resulting prediction by NNLL$_+$.
The matching to NLO is performed following the same procedure as Eq.~\eqref{eq:matching}.
We estimate the uncertainty associated with the choice of prescription by taking the difference between the two predictions, i.e.\ by computing $\text{NNLL}_+ - \text{NNLL}$.
%=======================================
\subsection*{$N$- and $\bar{N}$-resummation}\label{sec:nres}
%=======================================
In the $N \rightarrow \infty$ limit, the Mellin transforms of the plus distributions read \cite{Catani:1989ne,Catani:2003zt}
\begin{equation}
    \label{eq:logN_polynomial_Nres}
    \int_0^1 \diff \hat{\rho} \,\hat{\rho}^{N-1} \biggl[\frac{\log^k(1-\hat{\rho})}{1-\hat{\rho}}\biggr]_+ \simeq \sum_{m=0}^{k+1} a_{mk} \,(\log N + \gamma_E)^m + \mathcal{O}\left(1/N\right),
\end{equation}
where the coefficients $a_{mk}$ are polynomials in Riemann zeta values~\cite{Catani:1989ne}.
Due to the presence of a non-logarithmic $\gamma_E$ term in Eq.~\eqref{eq:logN_polynomial_Nres}, when the binomial expansion is carried out for each $m$, factors with lower powers of $\log N$ are produced.
Such terms are formally of higher logarithmic order compared to the $\log^m N$ term.
By reorganising the resummation in terms of $\bar{N} = N e^{\gamma_E}$, such that $\log\bar{N} \equiv \log N + \gamma_E$,
we can naturally include these terms in our calculation.
The former approach is referred to as ``$N$-resummation", the latter as ``$\bar{N}$-resummation".
For our main NNLL prediction we employ the $\bar{N}$-resummation approach, because it has already shown significantly better convergence compared to the $N$-resummation approach for several processes, see e.g.~\cite{AH:2020cok,Das:2019btv,vanBeekveld:2025ghw,AH:2022elh}.
However, we perform the calculation also using the $N$-resummation approach, to assess the impact of these terms of formally higher logarithmic accuracy.
The matching procedure is performed in analogy with Eq.~\eqref{eq:matching}.
The uncertainty corresponding to whether we resum logarithms of $N$ or $\bar{N}$ is estimated by taking the difference between predictions obtained within the two approaches.
See also App.\ B of Ref.~\cite{vanBeekveld:2025ghw} for a comparison of the two resummation approaches in $t\bar{t}t\bar{t}$ production at NLL$'$ accuracy.

%=======================================
\subsection*{Impact of subleading $\mathcal{O}(1/N)$ terms}\label{sec:powsup}
%=======================================
Threshold resummation is performed in the large-$N$ limit.
However, the interplay between the threshold factor $\rho^{-N}$, see Eq.~\eqref{eq:had_res_diff_xs}, and the large-$N$ suppression of the PDFs in Mellin space shifts the dominant contributions to the inverse Mellin integral towards values of $N$ that are only moderately large, see e.g.\ Ref.~\cite{Muselli:2015kba}. As a consequence, the impact of power-suppressed $1/N$ contributions, neglected in the Mellin transform~\eqref{eq:logN_polynomial_Nres}, can be sizeable. 
We assess it by including two subsets of such contributions. 

The first subset of power-suppressed terms can be included to all orders in $1/N$ by expanding the NNLL formula to NNLO, retaining only the NNLO contribution\footnote{The LO and NLO terms are discarded, since they are already included exactly through the matching of the NNLL result to the full NLO prediction.}.
We then transform it analytically back to momentum space using the inverse Mellin-transform relations collected in App.~\ref{sec:inversemellin}, Eqs.~\eqref{eq:mtinv0}--\eqref{eq:mtinv4}, thereby obtaining the approximate NNLO correction in momentum space, which we denote by $\Delta$NNLO: 
\begin{equation} \label{eq:aNNLO}
    \diff\sigma^{\Delta\text{NNLO}} = \int_{\mathcal{C}}\frac{\diff N}{2\pi i}\, \rho^{-N} \diff\tilde{\sigma}^{\text{NNLL}}|_{\mathcal{O}(\alpha_s^2)\text{-term}}\,.
\end{equation}
The second subset of power-suppressed contributions can be included by retaining the $\mathcal{O}(1/N)$ correction to the function $g_1(\lambda)$ appearing in the jet function, see Eq.~\eqref{eq:collinearfunctions}.%
\footnote{Note that if one were to consider also the next-to-soft part of the splitting function, as is appropriate to obtain an NLP LL resummation of colour-singlet production (see e.g.\ Ref.~\cite{vanBeekveld:2021hhv}), the sign of this specific correction would change. 
We confirmed that the resulting uncertainty from our prescription is conservative: including this next-to-soft contribution would reduce the uncertainty.}
Then, the LL jet function reads
\begin{equation}
    \ln\Delta^{{\rm LL + LL}_{1/N}}_i(N) = \frac{1}{\alpha_s}\, \left(g^{(1)}(\lambda) + \frac{1}{N}\tilde{g}^{(1)}(\lambda)\right),
\end{equation}
where the expression for the $\text{LL}_{1/N}$ function $\tilde{g}^{(1)}$ is derived in App.~\ref{sec:jetf_LL1oN}.
To avoid double counting power-suppressed contributions already accounted for by $\Delta$NNLO, we subtract from the new resummation formula, which we label as NNLL+LL$_{1/N}$, its expansion up to NNLO.
Therefore, to include both sets of power-suppressed terms, we define the following matching formula
\begin{equation} \label{eq:matching_nlp}
    \diff \sigma^{\text{NLO}+\text{NNLL}+\text{power-suppr.}} = \diff\sigma^{\text{NLO}} + \diff\sigma^{\Delta\text{NNLO}} + \left[\diff\sigma^{\text{NNLL+LL}_{1/N}}-\diff\sigma^{\text{NNLL+LL}_{1/N}}|_{\text{NNLO}}\right].
\end{equation}
Finally, we assess the size of these power-suppressed contributions by taking the difference between Eq.~\eqref{eq:matching_nlp} and our central prediction, see Eq.~\eqref{eq:matching}.

\subsection{Combination of theoretical uncertainties}
\label{sec:combination}
We treat the input uncertainties as independent of one another and of the perturbative uncertainties.
As stated in Sec.~\ref{sec:sources-resum}, the three resummation-specific sources of uncertainty can be treated as independent.
They are combined in quadrature in $\delta_{\rm res}$. 
In contrast, scale variations and the dependence on the top-quark mass renormalisation scheme probe higher-order contributions that share a common origin.
For this reason, we consider two approaches to combining these uncertainties.
One option is to add all the uncertainties in quadrature
\begin{equation}
    \label{eq:quadrature}
    \delta_{\rm tot}^{\rm quad} = \sqrt{
        \delta_{\rm scale}^2 +\delta_{\rm res}^2 + \delta_{m_t \, {\rm ren}}^2 + \delta_{{\rm PDF}+\alpha_s}^2 + \delta_{m_t \, \rm{val}}^2
    }\, ,
\end{equation}
where, following the prescription of the PDF4LHC working group~\cite{PDF4LHCWorkingGroup:2022cjn}, we define $\delta_{{\rm PDF}+\alpha_s}^2 = \delta_{{\rm PDF}}^2 + \delta_{\alpha_s}^2$.
A second, conservative, option is to estimate the total uncertainty by adding the scale and mass-renormalisation-scheme uncertainties linearly
\begin{equation}
    \label{eq:conservative}
    \delta_{\rm tot}^{\rm cons} = \sqrt{
        \left( \delta_{\rm scale} + \delta_{m_t \, {\rm ren}} \right)^2 +\delta_{\rm res}^2 + \delta_{{\rm PDF}+\alpha_s}^2 + \delta_{m_t \, \rm{val}}^2
    }\, .
\end{equation}

\section{Results}
\label{sec:results}
In this section, we present our results for $pp \to \ftop$.
Our main prediction is obtained at NLO+NNLL accuracy, using the pole renormalisation scheme for the top-quark mass.
The NLO contribution includes both QCD and EW corrections and is matched, according to Eq.~\eqref{eq:matching}, to the NNLL result obtained within the invariant-mass threshold-resummation framework.
We also provide estimates for the theoretical uncertainties discussed in Sec.~\ref{sec:uncertainties}.

In Sec.~\ref{sec:setup}, we provide the setup of the calculation.
Then, we present the results for the integrated cross section in Sec.~\ref{sec:totxs}.
In Sec.~\ref{sec:pole-msbar}, we investigate the dependence of our predictions on the choice of the top-quark mass renormalisation scheme.
Finally, in Sec.~\ref{sec:diffxs} we present the results for the invariant-mass distribution of the $\ftop$ final state.

%===================================
\subsection{Input parameters and computational setup}
\label{sec:setup}
%===================================
We present results for proton-proton collisions at the LHC at a centre-of-mass energy of $13.6$~TeV.
The top-quark pole mass is set to $m_t = 172.5$~GeV.
For the electroweak input parameters, we adopt the $G_\mu$ scheme, with $G_F = 1.166390 \times 10^{-5}$~GeV$^{-2}$, $m_W = 80.385$~GeV and $m_Z = 91.1876$~GeV.
We work in the five-flavour scheme and use as our default PDF set PDF4LHC21\_40\_pdfas~\cite{PDF4LHCWorkingGroup:2022cjn}, accessed through the LHAPDF interface~\cite{Buckley:2014ana}.
Since EW corrections are included in the NLO calculation, photon-initiated subprocesses also contribute.
Following the recommendation of the LHC Higgs Working Group~\cite{PDF4LHCWorkingGroup:2022cjn,LHCHXSWG_RunIII_XSec}, we evaluate the photon-initiated channels in the NLO calculation using the LUXqed\_plus\_PDF4LHC15\_nnlo\_100 PDF set~\cite{Manohar:2016nzj,Manohar:2017eqh}.%
\footnote{The photon-initiated channels contribute less than $1\%$ to both the NLO and NLO+NNLL cross sections.}

For the central predictions, the renormalisation and factorisation scales are set to a common value $\mu_R = \mu_F = \mu_0$.
In Ref.~\cite{vanBeekveld:2025ghw}, we observed a remarkable stability of the predictions across different central scale choices once NLL$'$ corrections are included.
This feature persists at NLO+NNLL accuracy, as we will show in Sec.~\ref{sec:motivations}.
In the following, we provide predictions for two central scale choices, $\mu_0 = Q$ and $\mu_0 = H_T/2$, where $Q$ is the invariant mass of the $\ftop$ system and $H_T = \sum_{i=1}^4(m_t^2 + p_{T,i}^2)^{1/2}$.
The former is the natural choice in the invariant-mass threshold resummation framework, whereas the latter is motivated by the findings of Ref.~\cite{vanBeekveld:2025ghw}, where it was shown to yield the smallest NLL$'$ resummation corrections w.r.t.\ the NLO, among the scale choices considered.%
\footnote{
The comparison between LO and NLO does not single out a preferred scale based on a better behaviour of the perturbative series (see Ref.~\cite{vanBeekveld:2025ghw}, Fig.~4).
}
When studying the dependence on the top-quark mass renormalisation scheme, for the renormalisation scale of the $\overline{\text{MS}}$ mass we consider the three choices $\mu_m = \overline{m}_t$, $2 \overline{m}_t$ and $\overline{m}_t/2$, where the parameter $\overline{m}_t$ is defined by the relation $m_t(\overline{m}_t) = \overline{m}_t$ and $\overline{m}_t = 163.2$ GeV as in Ref.~\cite{Saibel:2021krs}.
By varying $\mu_m$, the $\overline{\text{MS}}$ mass varies as well, i.e.\ $m_t(\overline{m}_t/2) = 172.8$ GeV and $m_t(2\overline{m}_t) = 155.0$~GeV.
The top-quark mass evolution is computed with the \textsf{RunDec} package~\cite{Chetyrkin:2000yt}, using five active flavours and four-loop QCD running.

As parameters of the MP contour, Eq.~\eqref{eq:had_res_diff_xs}, we take $C_{\rm MP} = 2.1$ and $\phi_{\rm MP} = 0.75\pi$.
To deal with the Coulomb limit in the soft anomalous dimension, see Eq.~\eqref{eq:cuspmass2reg}, we take $\delta = 0.1$.
The resummed predictions are obtained with an in-house code that makes use of colour-decomposed tree-level and one-loop amplitudes provided by a custom version of \textsf{OpenLoops}~\cite{Ossola:2007ax,vanHameren:2009dr,vanHameren:2010cp,Cascioli:2011va,Denner:2016kdg,Buccioni:2017yxi,Buccioni:2019sur}.
They are matched to fixed-order results obtained with \textsf{MG5\_aMC@NLO~v3.5.1}~\cite{Alwall:2014hca, Frederix:2018nkq}.
At fixed order, we include the complete NLO corrections, comprising both QCD and EW contributions~\cite{Frederix:2017wme}.

%===================================
\subsection{Total cross section}
\label{sec:totxs}
%===================================
In this subsection, we first present our main predictions for the total cross section, including all sources of theoretical uncertainty discussed in Sec.~\ref{sec:uncertainties}, using the setup outlined above (Sec.~\ref{sec:main-res}).
We then provide predictions for LHC at $13$ TeV and compare them with the Run 2 measurements from ATLAS~\cite{ATLAS:2023ajo} and CMS~\cite{CMS:2023ftu} (Sec.~\ref{sec:comparison}).
Finally, we compare predictions at different levels of accuracy and for several central scale choices to assess the improvement in perturbative stability achieved through resummation (Sec.~\ref{sec:motivations}).
%***********************************
\subsubsection{Main results}
\label{sec:main-res}
%***********************************
We start by considering the prediction obtained for the central scale choice $\mu_0 = Q$, which reads
\begin{equation}
\sigma^{\rm NLO+NNLL}_{\ftop,\,\mu_0=Q}
= 11.83 \,\underbrace{^{+21.0\%}_{-17.2\%}}_{\hyperref[sec:scale]{\text{scale}}} 
\,\underbrace{^{+5.0\%}_{-5.0\%}}_{\hyperref[sec:pdf]{\text{PDF}}} 
\,\underbrace{^{+3.7\%}_{-3.7\%}}_{\hyperref[sec:aS]{\alpha_s}} 
\,\underbrace{^{+3.4\%}_{-3.3\%}}_{\hyperref[sec:mt]{m_t\,\text{val}}}
\,\underbrace{^{+23.3\%}_{-0\%}}_{\hyperref[sec:mt_ren]{m_t\,\text{ren}}} 
\,\underbrace{^{+4.7\%}_{-13.4\%}}_{\hyperref[sec:sources-resum]{\text{res}}}  \,\text{fb}\,.
\label{eq:finalxsec}
\end{equation}
The central value is defined as described in Sec.~\ref{sec:theory}, and all sources of theoretical uncertainty discussed in Sec.~\ref{sec:uncertainties} are included.
The dominant source of theoretical uncertainty is the dependence on the top-quark mass renormalisation scheme, followed closely by the scale uncertainty.
The size of the resummation uncertainty suggests that subleading logarithmic and power-suppressed contributions are numerically relevant.
Finally, the parametric and PDF uncertainties are smaller, although not negligible.

In Tab.~\ref{tab:xsec_uncertainties} we provide the central values and a breakdown of all uncertainties for NLO and NLO+NNLL. 
In particular, the first two columns compare the NLO+NNLL result with the corresponding NLO prediction for $\mu_0=Q$.
%=====================================
% Table
%=====================================
\begin{table}[t]
    \centering
    \renewcommand{\arraystretch}{1.2}
    \setlength{\tabcolsep}{10pt}
    \begin{tabular}{lcccc}
        \toprule
        
        & \multicolumn{2}{c}{$\mu_0 = Q$}
        & \multicolumn{2}{c}{$\mu_0 = H_T/2$} \\
        \cmidrule(lr){2-3}
        \cmidrule(lr){4-5}
        & NLO & NLO+NNLL
        & NLO & NLO+NNLL \\
        \midrule
        $\bm{\sigma_{t\bar{t}t\bar{t}}}$ \textbf{[fb]} & $\mathbf{8.04}$ & $\mathbf{11.83}$ & $\mathbf{12.09}$ & $\mathbf{12.39}$ \\
        \midrule
        \multicolumn{5}{l}{\textit{Individual uncertainties}} \\ 
        \quad Scale                & $^{+30.6\%}_{-23.1\%}$ & $^{+21.0\%}_{-17.2\%}$ & $^{+29.1\%}_{-23.6\%}$ & $^{+22.2\%}_{-17.6\%}$ \\ \addlinespace
        \quad PDF                  & $^{+5.3\%}_{-5.3\%}$   & $^{+5.0\%}_{-5.0\%}$ & $^{+5.6\%}_{-5.6\%}$ & $^{+5.5\%}_{-5.5\%}$ \\ \addlinespace
        \quad $\alpha_s$           & $^{+3.1\%}_{-3.1\%}$     & $^{+3.7\%}_{-3.7\%}$ & $^{+3.8\%}_{-3.8\%}$ & $^{+3.8\%}_{-3.8\%}$ \\ \addlinespace
        \quad $m_t$ value          & $^{+3.3\%}_{-3.1\%}$   & $^{+3.4\%}_{-3.3\%}$ & $^{+3.5\%}_{-3.2\%}$ & $^{+3.4\%}_{-3.3\%}$ \\ \addlinespace
        \quad $m_t$ ren. scheme    &  $^{+60.7\%}_{-0\%}$  & $^{+23.3\%}_{-0\%}$ & $^{+48.2\%}_{-0\%}$ &  $^{+3.6\%}_{-9.7\%}$ \\ \addlinespace
        \quad Resummation         & -- & $^{+4.7\%}_{-13.4\%}$ & -- & $^{+7.7\%}_{-8.1\%}$ \\
        \midrule
        \multicolumn{5}{l}{\textit{Total uncertainty}} \\
        \quad  \textbf{Quadrature}   &  $\mathbf{^{+68.3\%}_{-24.1\%}}$ & $\mathbf{^{+32.4\%}_{-22.9\%}}$ & $\mathbf{^{+56.8\%}_{-24.8\%}}$ & $\mathbf{^{+25.0\%}_{-22.9\%}}$ \\ \addlinespace
        \quad \textbf{Conservative} & $\mathbf{^{+91.5\%}_{-24.1\%}}$ & $\mathbf{^{+45.0\%}_{-22.9\%}}$ & $\mathbf{^{+77.6\%}_{-24.8\%}}$ & $\mathbf{^{+28.0\%}_{-29.5\%}}$ \\
        \bottomrule
    \end{tabular}
    \caption{\textit{Predictions for the total cross section at $\sqrt{S}=13.6$~TeV at NLO and NLO+NNLL accuracy for the two central-scale choices $\mu_0=Q$ and $\mu_0=H_T/2$.
    The PDF4LHC21\_40\_pdfas PDF set is used.
    The central values are given together with the corresponding individual theoretical uncertainties and their combinations (see Sec.~\ref{sec:uncertainties}).}
    }
    \label{tab:xsec_uncertainties}
\end{table}
%=====================================
% END TABLE
%=====================================
The inclusion of soft-gluon corrections increases the predicted value for the cross section by $47.1\%$.
Moreover, it leads to a reduction in the scale uncertainty, with the larger (positive) component decreasing from $30.6\%$ at NLO to $21.0\%$ at NLO+NNLL.
More notably, the uncertainty associated with the top-quark mass renormalisation scheme is substantially reduced, as it decreases from $60.7\%$ at NLO to $23.3\%$ at NLO+NNLL.\footnote{
Recall that the mass-scheme uncertainty at NLO+NNLL is estimated from the aNNLO calculation (see Sec.~\ref{sec:mt_ren}).
}
This finding suggests that the theoretical uncertainty associated with $t\bar{t}t\bar{t}$ production has been underestimated in previous studies, where the dependence on the mass renormalisation scheme was not accounted for.
At both accuracies, the pole-mass prediction defines the lower bound of the envelope used to estimate this uncertainty, which therefore has only a positive component.
The cross-section values entering the envelope are reported in App.~\ref{sec:suppl-res}.
Meanwhile, the 
input uncertainties (see Sec.~\ref{sec:input}) are only mildly affected by resummation, and remain approximately unchanged.

We now provide more information on the resummation uncertainty, which, we remind the reader, originates from three independent sources (see Sec.~\ref{sec:sources-resum}).
We find that the inclusion of the considered subset of power-suppressed contributions shifts the prediction by $-11.8\%$.
Formally subleading-logarithmic contributions are also numerically relevant, as indicated by the differences between our main prediction and that obtained using the $\text{NNLL}_{+}$ definition ($+4.7\%$), as well as by the comparison with the $N$-resummed result ($-6.4\%$).
The term responsible for a significant shift in the $\text{NNLL}_{+}$ prediction is proportional to $\alpha_s^2 \, {\bf H}^{(1)} \tilde{{\bf S}}^{(1)}$.
These uncertainties combine to $\phantom{}^{+4.7\%}_{-13.4\%}$. 

As explained in Sec.~\ref{sec:combination}, we consider two approaches to combining the theoretical uncertainties.
By using either the quadrature combination, Eq.~\eqref{eq:quadrature}, or the conservative approach, Eq.~\eqref{eq:conservative}, we obtain
\begin{equation}
\begin{aligned}
    & \sigma^{\rm NLO}_{\ftop,\,\mu_0=Q} =
     \begin{cases}
        8.04^{+68.3\%}_{-24.1\%}\text{ fb (quad)},\\[3pt]
        8.04^{+91.5\%}_{-24.1\%}\text{ fb (cons)},
    \end{cases} % \\ \addlinespace
    & \sigma^{\rm NLO+NNLL}_{\ftop,\,\mu_0=Q} =
    \begin{cases}
        11.83^{+32.4\%}_{-22.9\%}\text{ fb (quad)},\\[3pt]
        11.83^{+45.0\%}_{-22.9\%}\text{ fb (cons)}.
    \end{cases}
\end{aligned}
\end{equation}
In both cases, the total uncertainty is larger in the positive direction, mainly due to the mass-scheme uncertainty.
This component is reduced by more than a factor of two upon including resummation.

%=====================================
We now consider the prediction obtained for the central scale choice $\mu_0 = H_T/2$:
%=====================================
\begin{equation}
\sigma^{\rm NLO+NNLL}_{\ftop,\,\mu_0=H_T/2}
= 12.39 \,\underbrace{^{+22.2\%}_{-17.6\%}}_{\hyperref[sec:scale]{\text{scale}}} 
\,\underbrace{^{+5.5\%}_{-5.5\%}}_{\hyperref[sec:pdf]{\text{PDF}}} 
\,\underbrace{^{+3.8\%}_{-3.8\%}}_{\hyperref[sec:aS]{\alpha_s}} 
\,\underbrace{^{+3.4\%}_{-3.3\%}}_{\hyperref[sec:mt]{m_t\,\text{val}}}
\,\underbrace{^{+3.6\%}_{-9.7\%}}_{\hyperref[sec:mt_ren]{m_t\,\text{ren}}} 
\,\underbrace{^{+7.7\%}_{-8.1\%}}_{\hyperref[sec:sources-resum]{\text{res}}} 
\,\text{fb}\,.
\label{eq:finalxsecHTover2}
\end{equation}
The predicted total cross section is slightly larger than the central prediction for $\mu_0=Q$. 
The scale uncertainty constitutes now the largest source of theoretical uncertainty.
As for $\mu_0=Q$, also here the resummation uncertainty is numerically relevant, and the input uncertainties are small but not negligible.
However, the uncertainty associated with the top-quark mass renormalisation scheme is substantially smaller than that for $\mu_0=Q$.
We will discuss this further in Sec.~\ref{sec:pole-msbar}.

The last two columns of Tab.~\ref{tab:xsec_uncertainties} compare the NLO and NLO+NNLL predictions for $\mu_0 = H_T/2$.
The impact of soft-gluon resummation on the central prediction amounts in this case to only $2.5\%$.
Strikingly, the dependence on the top-quark mass renormalisation scheme is significantly reduced, with the positive component decreasing from $48.2\%$ at NLO to $3.6\%$ at NLO+NNLL.
In the latter case, this uncertainty also exhibits a negative component ($9.7\%$).
The inclusion of soft-gluon corrections also leads to a reduction of the scale uncertainty, with the larger (positive) component decreasing from $29.1\%$ at NLO to $22.2\%$ at NLO+NNLL.
As for $\mu_0 = Q$, the input uncertainties remain essentially unchanged.

Turning to the resummation-related uncertainties, the one associated with the $N$-resummed prediction changes sign compared with the $\mu_0=Q$ case ($+5.1\%$), whereas the other two exhibit similar behaviour for both central-scale choices ($+5.8\%$ for the NNLL$_+$ contribution, $-8.1\%$ for the power-suppressed terms). 
Together, they combine to $\phantom{}^{+7.7\%}_{-8.1\%}$. 

By combining the uncertainties, either in quadrature, Eq.~\eqref{eq:quadrature}, or by using the conservative approach, Eq.~\eqref{eq:conservative}, we obtain
\begin{equation}
\begin{aligned}
    & \sigma^{\rm NLO}_{
    \ftop,\, \mu_0=H_T/2} =
     \begin{cases}
        12.09^{+56.8\%}_{-24.8\%}\text{ fb (quad)},\\[3pt]
        12.09^{+77.6\%}_{-24.8\%}\text{ fb (cons)},
    \end{cases} % \\ \addlinespace
    & \sigma^{\rm NLO+NNLL}_{\ftop,\,  \mu_0=H_T/2} =
    \begin{cases}
        12.39^{+25.0\%}_{-22.9\%}\text{ fb (quad)},\\[3pt]
        12.39^{+28.0\%}_{-29.5\%}\text{ fb (cons)}.
    \end{cases}
\end{aligned}
\end{equation}
Similarly to the case of $\mu_0=Q$, the positive component of the uncertainty is reduced by more than a factor of two upon including resummation.
The resulting NLO+NNLL prediction has a smaller total theoretical uncertainty than that obtained for $\mu_0=Q$, regardless of the combination approach employed.

\begin{figure}[t]
    \centering
    \includegraphics[width=\textwidth]{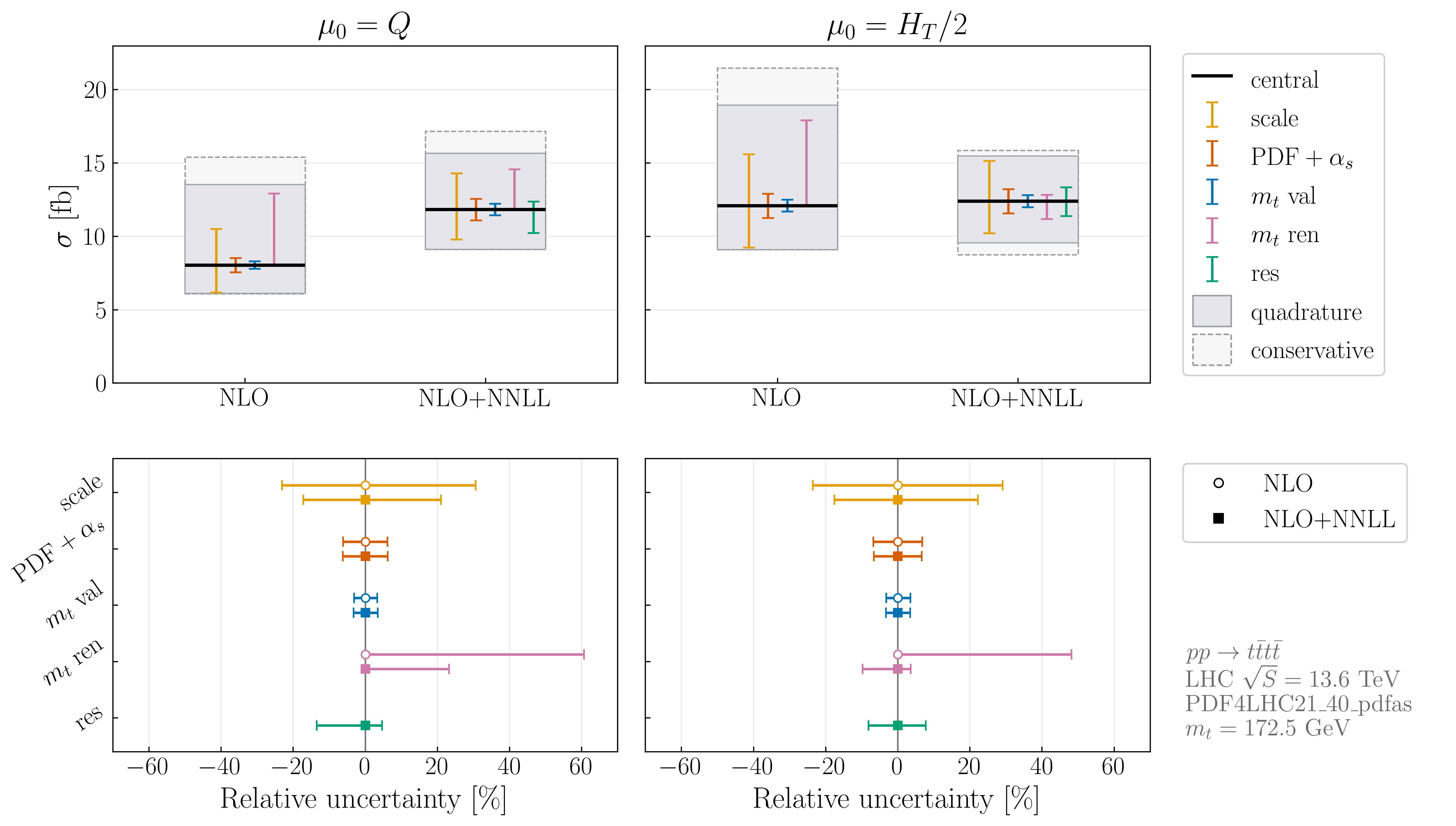}
    
    \caption{\it Predictions for the total cross section of the $pp\rightarrow t\bar{t}t\bar{t}$ process at NLO and NLO+NNLL accuracy. The individual sources of theoretical uncertainty are shown, together with two estimates of the total uncertainty obtained using the combination prescriptions described in Sec.~\ref{sec:combination}.
    }
    \label{fig:tot_xs}
\end{figure}

In Fig.~\ref{fig:tot_xs}, we graphically compare the NLO and NLO+NNLL predictions, together with their corresponding uncertainties, for the central scale choices $\mu_0=Q$ (left) and $\mu_0 = H_T/2$ (right). 
%===================================
% FIGURE BEGIN v2
%===================================
%===================================
% FIGURE END v2
%===================================
The upper panels show the predicted cross sections (black lines) with the corresponding uncertainty bars: the scale uncertainty in yellow, the combined PDF+$\alpha_s$ uncertainty in orange, the uncertainty on the top-quark pole mass value in blue, the uncertainty on the mass renormalisation scheme in pink, and the combined resummation uncertainty in green.
We also show the total theoretical uncertainty obtained by combining the various sources in quadrature (grey bands with solid edges) and by using the conservative approach (grey bands with dashed edges), as defined in Eqs.~\eqref{eq:quadrature}--\eqref{eq:conservative}.
The lower panels compare, for each source, the relative uncertainties at NLO and NLO+NNLL.

In summary, the sizeable mass-scheme dependence observed at NLO highlights the limitations of uncertainty estimates based on scale variations alone and underlines the importance of a comprehensive assessment of theoretical uncertainties for $pp \rightarrow t\bar{t}t\bar{t}$.
The inclusion of NNLL resummation substantially improves the perturbative stability of the predictions and reduces the overall uncertainty.
Nevertheless, a significant residual theoretical uncertainty remains.

%***********************************
\subsubsection{Comparison to experimental measurements}
\label{sec:comparison}
\begin{figure}[t]
    \centering
    \includegraphics[width=0.8\textwidth]{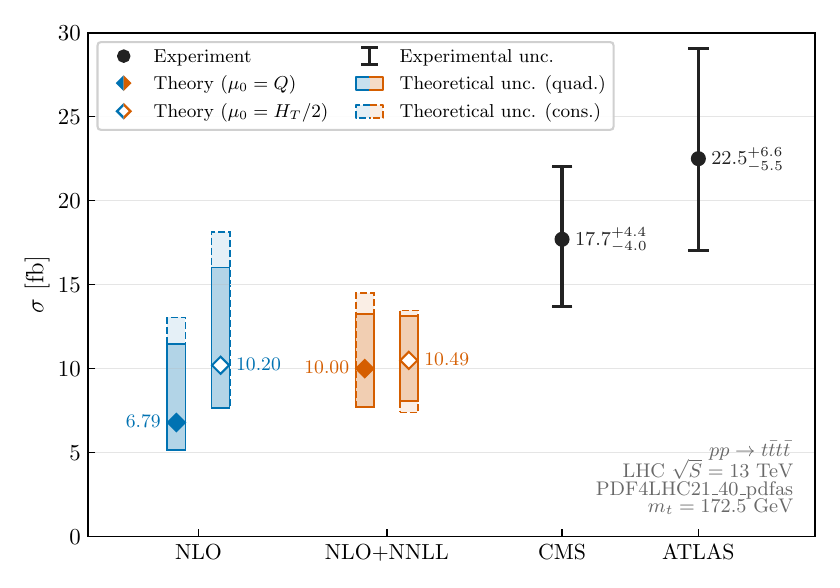}
    \caption{\it 
    Comparison of the NLO and NLO+NNLL predictions with the experimental measurements of the $\ftop$ total cross section at $\sqrt{S} = 13$~TeV of Ref.~\cite{CMS:2023ftu} (CMS) and Ref.~\cite{ATLAS:2023ajo} (ATLAS).
    Solid-edged bands show the total uncertainty as obtained by adding all sources in quadrature, Eq.~\eqref{eq:quadrature}, and dashed-edged bands indicate the conservative combination, Eq.~\eqref{eq:conservative}.  
    Error bars on the measurements show the experimental uncertainty, with the statistical and systematic components combined in quadrature. 
    }
    \label{fig:comp-to-exp}
\end{figure}

%***********************************
In this subsection, we present predictions for $pp\rightarrow t\bar{t}t\bar{t}$ production at the LHC centre-of-mass energy of $13$ TeV, allowing for a direct comparison with the Run 2 measurements.
The relative importance of the various uncertainties follows the same pattern as at 13.6~TeV, and we refer to Sec.~\ref{sec:main-res} for their discussion. 
The exact numbers for the 13~TeV results can be found in App.~\ref{sec:suppl-res}.
Throughout this subsection, uncertainties are quoted in fb rather than as percentages, following the convention adopted by the experimental collaborations.
The ATLAS result~\cite{ATLAS:2023ajo} reads
\begin{equation}
    \sigma^{\rm ATLAS}_{\ftop} = 22.5^{+4.7}_{-4.3}\text{(stat)}^{+4.6}_{-3.4}\text{(syst) fb} = 22.5^{+6.6}_{-5.5}\text{ fb}\,,
\end{equation}
while CMS~\cite{CMS:2023ftu} measured a cross section of 
\begin{equation}
    \sigma^{\rm CMS}_{\ftop} = 17.7^{+3.7}_{-3.5}\text{(stat)}^{+2.3}_{-1.9}\text{(syst) fb} = 17.7^{+4.4}_{-4.0}\text{ fb}\,.
\end{equation}
In both cases, the statistical and systematic uncertainties have been combined in quadrature~\cite{ATLAS:2023ajo,CMS:2023ftu}.
The NLO and NLO+NNLL predictions at $13$ TeV for the scale choice $\mu_0 = Q$ read
\begin{equation}
        \sigma^{\rm NLO}_{\ftop,\,\mu_0=Q}
    =
    \begin{cases}
        6.79^{+4.67}_{-1.65}\text{ fb (quad)},\\[3pt]
        6.79^{+6.25}_{-1.65}\text{ fb (cons)},
    \end{cases}
    \qquad \hspace{20.1pt}
    \sigma^{\rm NLO+NNLL}_{\ftop,\,\mu_0=Q}
    =
    \begin{cases}
        10.00^{+3.25}_{-2.29}\text{ fb (quad)},\\[3pt]
        10.00^{+4.50}_{-2.29}\text{ fb (cons)},
    \end{cases}
    \hspace{10.1pt}
\end{equation}
where we report the total theoretical uncertainties obtained using both the quadrature and conservative combination prescriptions.
Similarly, for $\mu_0 = H_T/2$ the predictions are
\begin{equation}
    \sigma^{\rm NLO}_{\ftop,\,\mu_0=H_T/2}
    =
    \begin{cases}
        10.20^{+5.82}_{-2.54}\text{ fb (quad)},\\[3pt]
        10.20^{+7.95}_{-2.54}\text{ fb (cons)},
    \end{cases}
    \qquad
    \sigma^{\rm NLO+NNLL}_{\ftop,\,\mu_0=H_T/2}
    =
    \begin{cases}
        10.49^{+2.63}_{-2.41}\text{ fb (quad)},\\[3pt]
        10.49^{+2.97}_{-3.10}\text{ fb (cons)}.
    \end{cases}
\end{equation}
Fig.~\ref{fig:comp-to-exp} compares our theoretical predictions with the experimental measurements.
%===================================
% FIGURE BEGIN 
%===================================
%===================================
% FIGURE END v2
%===================================
The NLO predictions are shown in blue, while the NLO+NNLL predictions are shown in orange. The theoretical central values are displayed together with their total uncertainties, with solid-edged bands representing the quadrature combination and dashed-edged bands the conservative combination. The experimental measurements are shown in black, together with their error bars.
Our NLO+NNLL predictions differ from the CMS and ATLAS measurements by at most $1.5$ standard deviations and $2.0$ standard deviations, respectively.
These results indicate overall consistency between theory and experiment, despite the tendency of the experimental central values to lie above the theoretical predictions.

%***********************************
\subsubsection{Perturbative stability of the predictions}
\label{sec:motivations}
\begin{figure}[t]
    \centering
    \includegraphics[width=\textwidth]{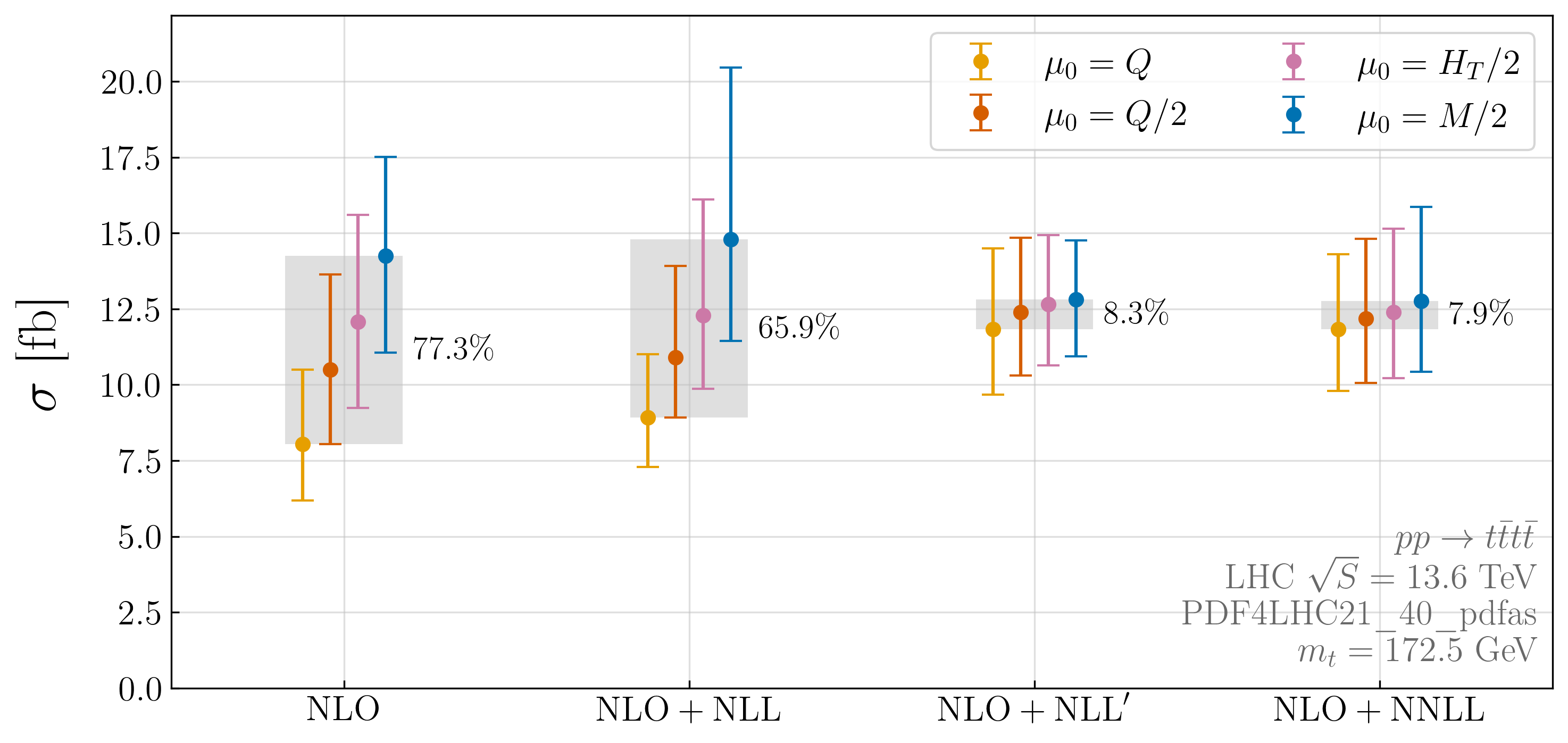}
    \caption{\it Predictions for the total cross section for the $pp \rightarrow \ftop$ process at several levels of accuracy, using different scale choices.
    The error bars represent the scale uncertainty estimated through the $7$-point variation method, while the grey bands indicate the relative spread among the central predictions at each perturbative accuracy.}
    \label{fig:tot_xs_various_acc}
\end{figure}

%***********************************
In this subsection, we investigate the impact of threshold resummation on the perturbative stability of our predictions.
Therefore, we present results at NLO, NLO+NLL, NLO+NLL$'$ and NLO+NNLL accuracies for the scale choices $\mu_0 = Q$, $Q/2$, $H_T/2$, $M/2$, where $M=4m_t$.
A graphical comparison of the predictions for the total cross section is shown in Fig.~\ref{fig:tot_xs_various_acc}, while the numerical values are reported in App.~\ref{sec:suppl-res}.
% Figure
At each perturbative accuracy, we quantify the stability of the predictions with respect to the choice of the central scale by evaluating the relative spread between the largest and smallest central predictions, i.e.\ the grey area in Fig.~\ref{fig:tot_xs_various_acc}.
We observe a spread of $77.3\%$ at NLO, of $65.9\%$ at NLO+NLL, of $8.3\%$ at NLO+NLL$'$ and $7.9\%$ at NLO+NNLL.
As already observed in~\cite{vanBeekveld:2025ghw}, NLL$'$ corrections drastically improve the stability of the predictions.
This stability is maintained at NLO+NNLL accuracy. 
The NNLL corrections relative to the NLO+NLL$'$ predictions are small, ranging from $-2\%$ to $0\%$ across the central scale choices considered.
This provides further evidence of the perturbative stability of the resummed predictions.
However, as we discuss below, the size of the individual scale uncertainties are slightly larger at NLO+NNLL than at NLO+NLL$'$ for certain values of the central scale.

To better understand the pattern of scale uncertainties, we investigate separately the dependence of our predictions on $\mu_R$ and $\mu_F$.
At NLO, the residual dependence on $\mu_F$ is considerably weaker than that on $\mu_R$, and the 7-point scale uncertainty is dominated by the simultaneous variation of the two scales.
In contrast, at NLO+NLL$'$ and NLO+NNLL, the individual scale dependencies become comparable in size, with the independent variation of $\mu_R$ mainly responsible for the 7-point envelope.
However, the simultaneous variation of the two scales ($\mu_R=\mu_F$) leads to sizeable numerical cancellations and yields stable predictions across different central scale choices.
A similar pattern in the scale dependence of fixed-order and resummed predictions was observed for Higgs and $t\bar{t}H$ production in Ref.~\cite{Catani:2003zt} and Ref.~\cite{Kulesza:2017ukk}, respectively.
More generally, the interplay between the explicit scale dependence entering the resummation functions $g^{(2)}$ and $g^{(3)}$, the running of $\alpha_s$, the PDF evolution and the non-logarithmic corrections modifies the numerical compensation of scale-dependent contributions beyond NLO~\cite{Catani:2003zt,vanBeekveld:2019cks}.
As previously mentioned, when going from NLO+NLL$'$ to NLO+NNLL, we observe a further slight improvement in the convergence of the central predictions.
However, this is not accompanied by a systematic reduction of the 7-point scale uncertainty. For $t\bar{t}H$, $t\bar{t}Z$ and $t\bar{t}W$ production, the results of Ref.~\cite{Kulesza:2020nfh} show that the largest reduction in scale uncertainty when going from NLO+NLL$'$ to NLO+NNLL is achieved for $\mu_0=Q$, with the improvement becoming progressively less pronounced for smaller central scale choices.
For $t\bar{t}t\bar{t}$ production, we instead see that the scale uncertainty increases slightly for $\mu_0=Q/2$, $H_T/2$ and $M/2$.
We attribute this to two features of four-top-quark production.
First, the Born cross section is proportional to $\alpha_s^4$ rather than $\alpha_s^2$.
The hard function compensates the $\mu_R$ dependence of this factor only at $\mathcal{O}(\alpha_s^5)$, through the term $4b_0\alpha_s\log(\mu_R^2/Q^2)\,\mathbf{H}^{(0)}$ contained in $(\alpha_s/\pi)\mathbf{H}^{(1)}$; beyond this order the compensation would require $\mathbf{H}^{(2)}$.
The additional NNLL contributions multiply this strongly scale-dependent hard function, and the scale-compensating terms that enter through $g^{(3)}$ are not sufficient to counter the effect.
Second, these uncompensated terms grow with $\log(Q^2/\mu_R^2)$, which is large for central scales well below $Q$.

%===================================
\subsection{Top-quark mass renormalisation scheme dependence}
\label{sec:pole-msbar}
%===================================
In this subsection, we further investigate the top-quark mass renormalisation scheme dependence in $pp\rightarrow \ftop$.
To this end, we present results at NLO and aNNLO accuracies (excluding the EW contributions), using both the pole and $\overline{\text{MS}}$ renormalisation schemes for the top-quark mass.
We denote the predictions presented in this subsection by \NLOQCD{} and \aNNLOQCD{}, to distinguish them from those discussed in the previous sections, which include the full NLO contributions.
The renormalisation and factorisation scales are set to a common value $\mu_R = \mu_F = \mu_0$, and we present predictions for the central-scale choices $\mu_0 = Q$, $Q/2$, $H_T/2$ and $M$.\footnote{When studying the scale $\mu_0 = M/2$, we observed that this choice 
artificially increases the size of the scale logarithms at aNNLO, 
which reduces only at the full resummed level. 
For this particular study of the top-quark mass renormalisation scheme, we therefore consider this scale too small, and thus use $M$ instead (also see the discussion at the end of Sec.~\ref{sec:motivations}). 
} 
The scale $M$ is defined as $M=4\,m_t$ in the pole scheme, and as $M=4\, m_t(\mu_m)$ in the $\overline{\text{MS}}$ scheme.\footnote{Following Ref.~\cite{Catani:2020tko}, for the fixed scale choice the partial derivatives with respect to the top-quark mass entering the definition of the $\overline{\text{MS}}$ cross section are evaluated at fixed values of $\mu_R$ and $\mu_F$.
Not fixing them in the derivatives would lead to small differences of approximately $2\%$ at \NLOQCD{} and $3\%$ at \aNNLOQCD{}.}
The mass renormalisation scale is set to $\mu_m = \overline{m}_t$. 
We estimate the scale uncertainty through the $7$-point variation method, see Eq.~\eqref{eq:7-pt-var}.
The predictions for the $pp \rightarrow \ftop$ total cross section are reported in Tab.~\ref{tab:pole-msbar}.
\begin{table}[t]
\centering
\renewcommand{\arraystretch}{1.25}
\begin{tabular}{c @{\hspace{2.5em}} ccc @{\hspace{2.5em}} ccc}
\toprule
 & \multicolumn{3}{c}{\NLOQCD{}} & \multicolumn{3}{c}{\aNNLOQCD{}} \\
\cmidrule(lr){2-4} \cmidrule(lr){5-7}
$\mu_0$ & \footnotesize{pole  [fb]} & \footnotesize{\MSbar{}  [fb]} & $\frac{\overline{\mathrm{MS}}}{\mathrm{pole}}$ & \footnotesize{pole  [fb]} & \footnotesize{\MSbar{}  [fb]} & $\frac{\overline{\mathrm{MS}}}{\mathrm{pole}}$ \\
\midrule
$Q$ & $7.10^{+34.4\%}_{-25.5\%}$ & $9.23^{+31.6\%}_{-24.4\%}$ & $1.30$ & $9.56^{+25.4\%}_{-20.0\%}$ & $11.07^{+23.7\%}_{-19.1\%}$ & $1.16$ \\
$Q/2$ & $9.55^{+33.0\%}_{-25.6\%}$ & $12.15^{+28.5\%}_{-24.0\%}$ & $1.27$ & $10.86^{+24.9\%}_{-20.0\%}$ & $11.80^{+22.6\%}_{-20.7\%}$ & $1.09$ \\
$H_T/2$ & $11.09^{+32.0\%}_{-25.7\%}$ & $13.95^{+26.1\%}_{-23.7\%}$ & $1.26$ & $11.44^{+24.6\%}_{-19.9\%}$ & $11.85^{+21.9\%}_{-27.9\%}$ & $1.04$ \\
$M$ & $10.12^{+32.1\%}_{-25.6\%}$ & $13.02^{+27.5\%}_{-24.0\%}$ & $1.29$ & $10.98^{+24.8\%}_{-19.9\%}$ & $11.92^{+22.5\%}_{-24.0\%}$ & $1.09$ \\
\bottomrule
\end{tabular}
\caption{\it Predictions for the total cross section for the $pp \rightarrow \ftop$ process at \NLOQCD{} and \aNNLOQCD{}, using both the pole and $\overline{\text{MS}}$ renormalisation schemes for the top-quark mass.
Predictions are obtained for different $\mu_R$ and $\mu_F$ scale choices and using the PDF4LHC21\_40\_pdfas PDF set.
For the $\overline{\text{MS}}$ calculation $\mu_m = \overline{m}_t$ is used.
Results are obtained for 13.6 TeV LHC.
Reported are the scale uncertainties obtained using the 7-point variation method, as well as the ratios of the cross sections obtained in the two mass renormalisation schemes.} 
\label{tab:pole-msbar}
\end{table}
%====================================
The relative difference between the predictions obtained in the two mass renormalisation schemes is substantially reduced at \aNNLOQCD{} in comparison to \NLOQCD{}.
For the scale choice $\mu_0=Q$, it decreases from $30\%$ to $16\%$.
For $\mu_0=Q/2$ the relative difference goes down from $27\%$ to $9\%$, while for $\mu_0 = M$ from $29\%$ to $9\%$.
The most pronounced reduction is observed for $\mu_0 = H_T/2$, where the relative difference decreases from $26\%$ to just $4\%$.
Moreover, we observe better stability of the \aNNLOQCD{} predictions with respect to the central scale choice compared to the \NLOQCD{} ones.
Specifically, we obtain a spread in central values (defined as the relative difference between the largest and the smallest value) of 56.2\% at \NLOQCD{} in the pole scheme, of 51.1\% at \NLOQCD{} in the $\overline{\text{MS}}$ scheme, of 19.7\% at \aNNLOQCD{} in the pole scheme, and of 7.7\% at \aNNLOQCD{} in the $\overline{\text{MS}}$ scheme.
At \NLOQCD{}, the scale uncertainty is smaller in the \MSbar{} scheme than in the pole scheme, whereas at \aNNLOQCD{} the relative size of the uncertainties depends on the central-scale choice.
Moving from \NLOQCD{} to \aNNLOQCD{} in a given scheme, we observe a reduction in the scale uncertainty for all scale choices, with the sole exception of $\mu_0=H_T/2$ in the \MSbar{} scheme.

\begin{figure}[t]
    \centering
    \includegraphics[width=\textwidth]{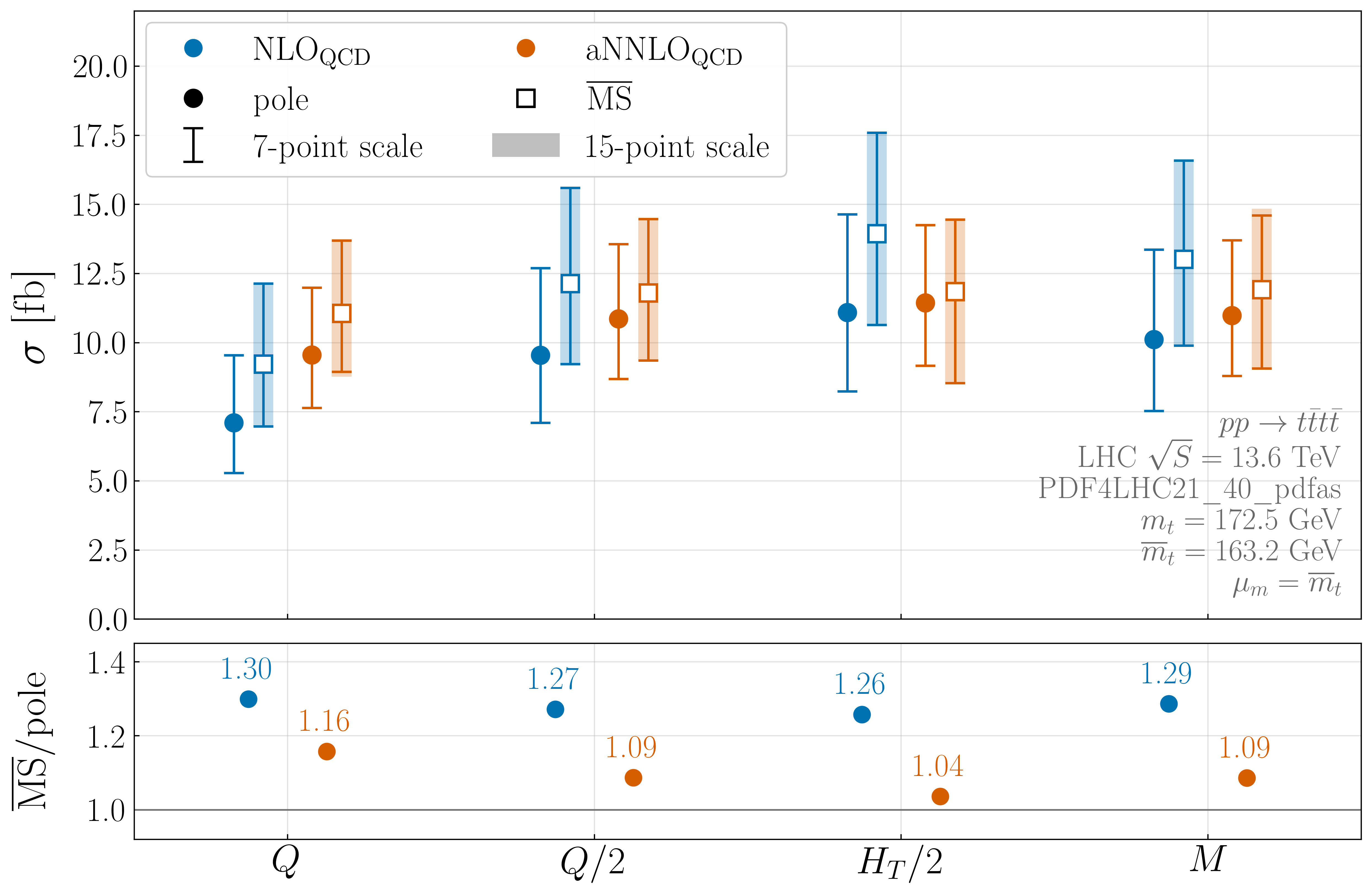}
    \caption{\it Total $\ftop$ cross section at $\sqrt{S}=13.6$~TeV at \NLOQCD{} (blue) and \aNNLOQCD{} (orange), in the pole (filled circles) and $\overline{MS}$ (open squares) schemes for the top-quark mass, for four central scale choices.
Error bars show the 7-point scale uncertainty, while error bands show the 15-point variation for the $\overline{MS}$ results.
The lower panel shows the ratio of the $\overline{MS}$ to the pole central values.}
    \label{fig:tot_xs_pole-msbar}
\end{figure}

Next, we also consider results obtained using the $15$-point variation method for the $\overline{\text{MS}}$ results to account for the dependence on $\mu_m$~\cite{Catani:2020tko}.
Specifically, the scales are varied in the range
\begin{align}
	\label{eq:15-pt-var}
    \nonumber
	\biggl( \frac{\mu_R}{\mu_0}, \frac{\mu_F}{\mu_0},\frac{\mu_m}{\overline{m}_t} \biggr) & \in \bigl\{ (0.5,0.5,1), (0.5,1,1), (1,0.5,1), (1,1,1), (1,2,1), (2,1,1), (2,2,1), \\ \nonumber
    &\quad\quad (0.5,0.5,0.5), (0.5,1,0.5), (1,0.5,0.5), (1,1,0.5), \\[1.2ex]
    &\quad\quad (1,1,2),(1,2,2), (2,1,2), (2,2,2)
    \bigr\}.
\end{align}
At \NLOQCD{}, the $7$-point and $15$-point prescriptions yield identical scale uncertainties, whereas at \aNNLOQCD{} differences are observed only in the \MSbar{} predictions 
for $\mu_0 = Q$ and $\mu_0 = M$.
Specifically, for $\mu_0 = Q$ the lower uncertainty increases from $-19.1\%$ to $-20.8\%$, while for $\mu_0 = M$ the upper uncertainty increases from $+22.5\%$ to $+24.5\%$.
This behaviour is illustrated in Fig.~\ref{fig:tot_xs_pole-msbar}.
In summary, the relative $\mathcal{O}(\alpha_s^2)$ corrections obtained from the expansion of the NNLL-resummed result substantially reduce the dependence of the predictions on the choice of the top-quark mass renormalisation scheme.
%====================================
% Figure
%====================================
%====================================

%===================================
\subsection{Invariant-mass distribution}
\label{sec:diffxs}
%===================================
With the increased statistics provided by the LHC Run 3 data, the first differential measurements of four-top-quark production are coming within reach.
In view of these experimental prospects, in this section we present our predictions for the invariant-mass distribution of the $\ftop$ system.
We first assess the size of the NNLL soft-gluon corrections for our two main central-scale choices, $\mu_0 = Q$ and $\mu_0 = H_T/2$.
We then investigate the dependence of the differential predictions on the choice of central scale, extending to NLO+NNLL the stability already observed at NLO+NLL$'$ accuracy in Ref.~\cite{vanBeekveld:2025ghw}.
Finally, we assess also at the differential level the main sources of theoretical uncertainty.
Obtaining the uncertainty for the  top-quark mass renormalisation-scheme dependence is computationally very costly for the full invariant-mass distribution.
For this reason, we restrict the study of the top-quark mass renormalisation-scheme dependence to the integrated cross section.
Nevertheless, presenting the differential uncertainty breakdown provides useful insights into how the other sources of theoretical uncertainty evolve across the invariant-mass spectrum.

\begin{figure}[t]
    \centering
    \includegraphics[width=0.48\textwidth]{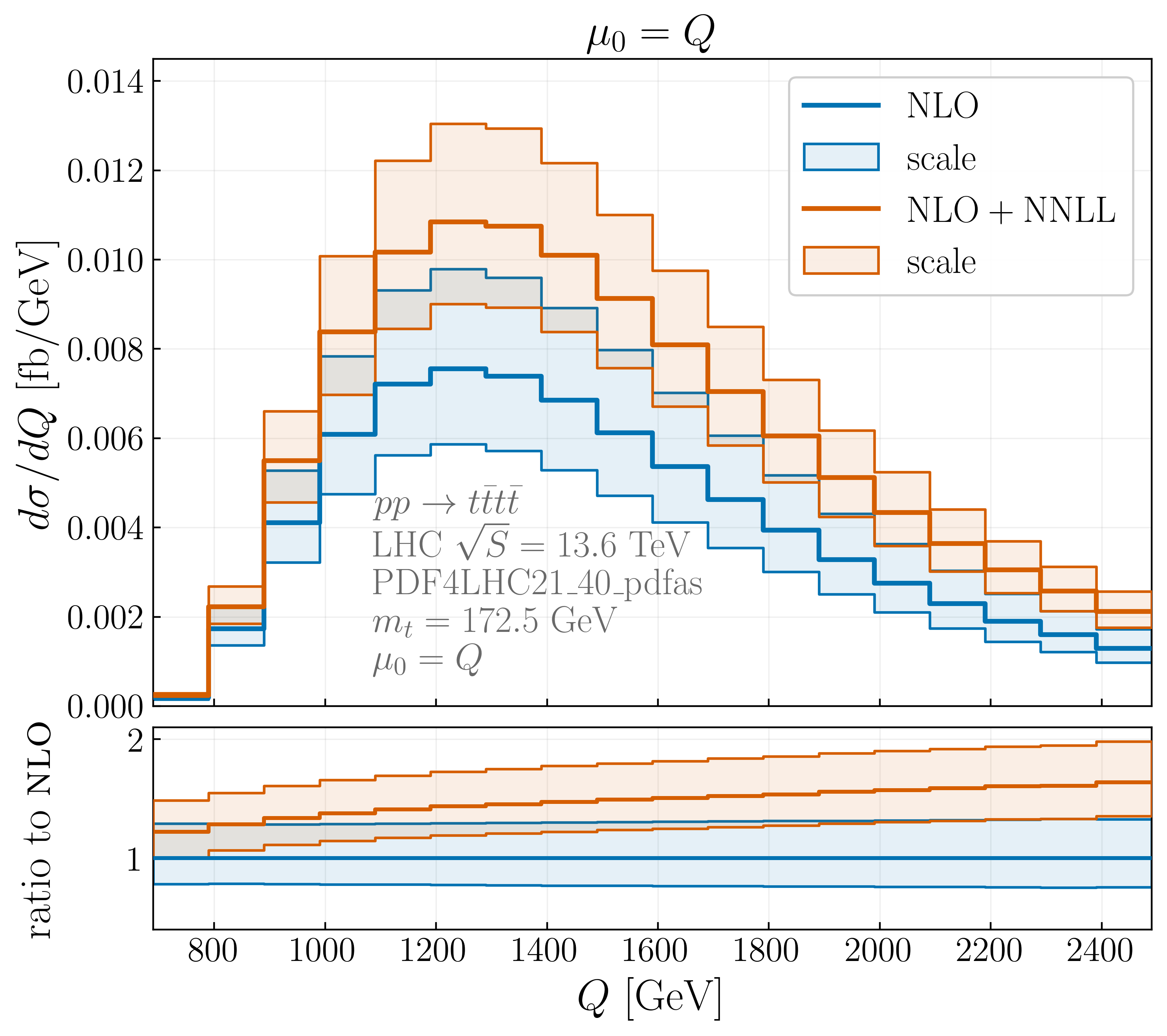}    \includegraphics[width=0.48\textwidth]{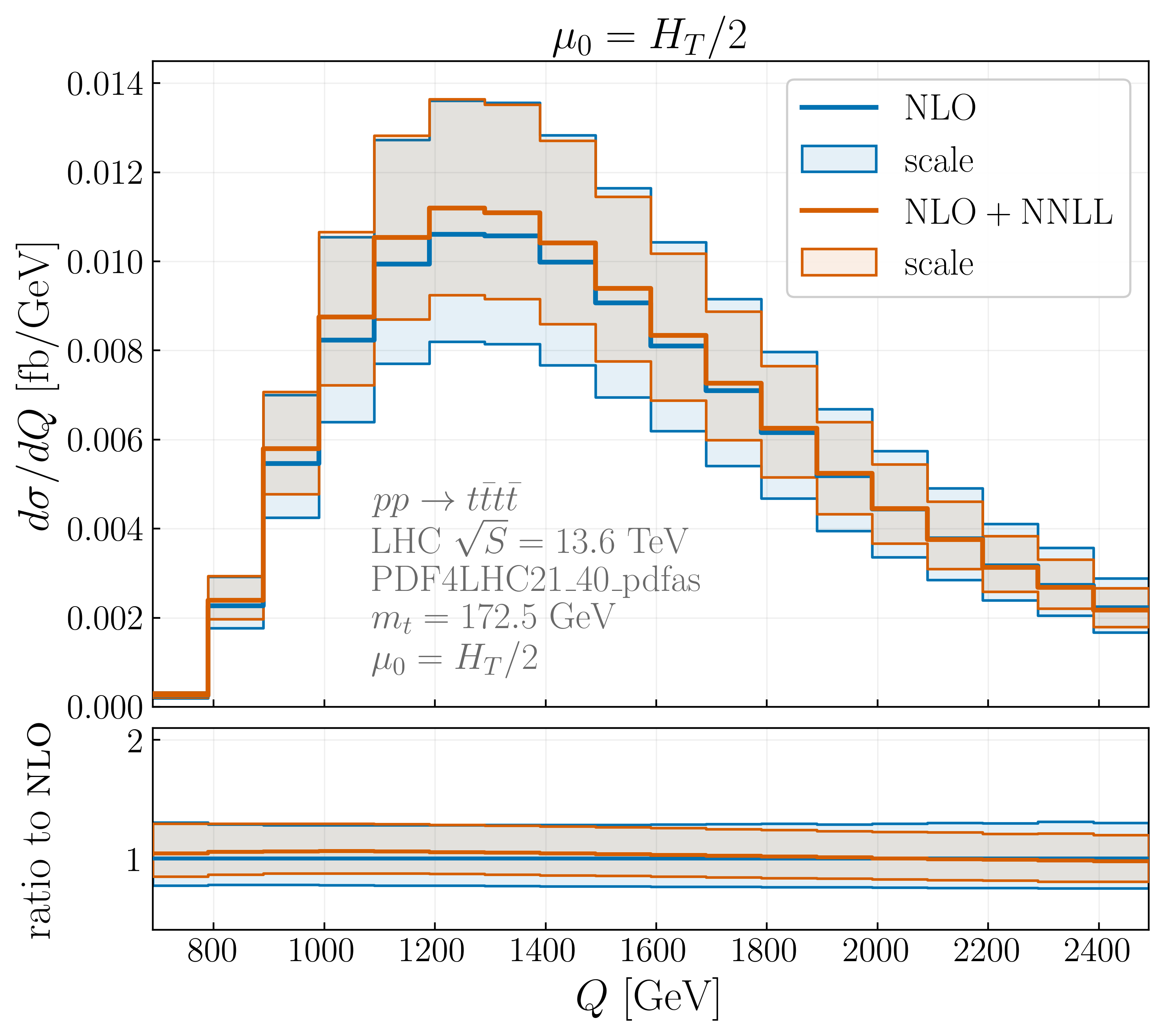}
    \caption{\it Invariant-mass distribution of the $t\bar{t}t\bar{t}$ system at NLO and at NLO+NNLL accuracy for $\mu_0=Q$ (left) and $\mu_0=H_T/2$ (right).
    The upper panels show the absolute distributions, the lower panels the distributions normalised bin-by-bin to the NLO central prediction.
    The shaded bands correspond to the uncertainty from  scale variation.
    }
    \label{fig:diffxs_compare}
\end{figure}

In Fig.~\ref{fig:diffxs_compare}, we compare the NLO (blue) and NLO+NNLL (orange) invariant-mass distributions for the scale choices $\mu_0 = Q$ (left) and $\mu_0 = H_T/2$ (right).
%===================================
% FIGURE BEGIN
%===================================
%===================================
% FIGURE END
%===================================
For each plot, the upper panel shows the absolute distributions with their scale uncertainty (shaded bands), while the lower panel displays the ratio to the NLO distribution.
The distributions reach their maximum in correspondence of the bin centred at $Q=1240$~GeV.
For $\mu_0 = Q$, the NNLL corrections are sizeable and positive throughout the entire invariant-mass range considered.
They increase with $Q$ from $22\%$ to $64\%$, reflected in a shape modification.
For $\mu_0 = H_T/2$, the corrections are small and vary in the range $[-2\%,+6\%]$.
For both scale choices, we observe a substantial reduction of the scale uncertainty.

\begin{figure}[t]
    \centering
    \includegraphics[width=0.48\textwidth]{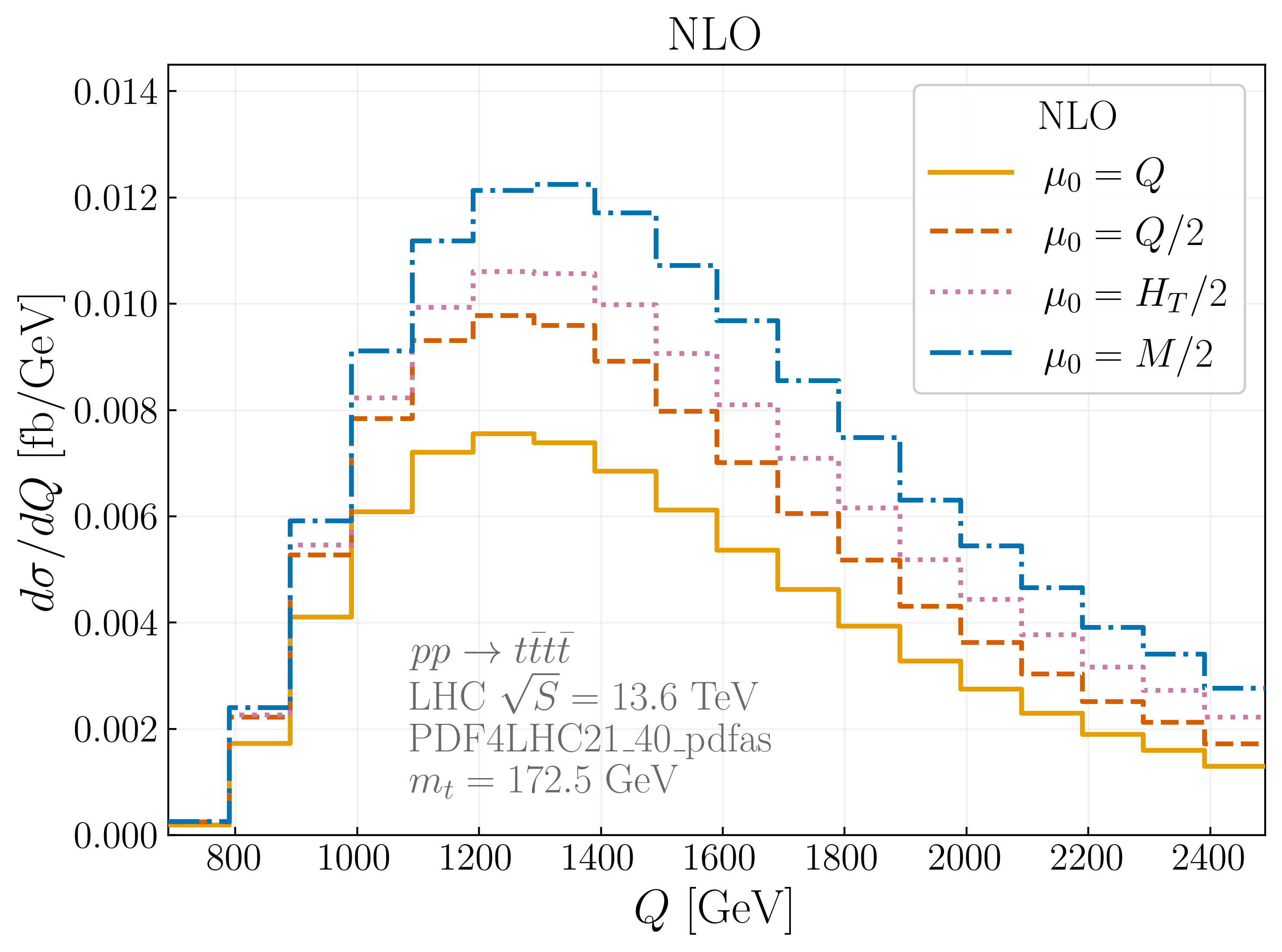}    \includegraphics[width=0.48\textwidth]{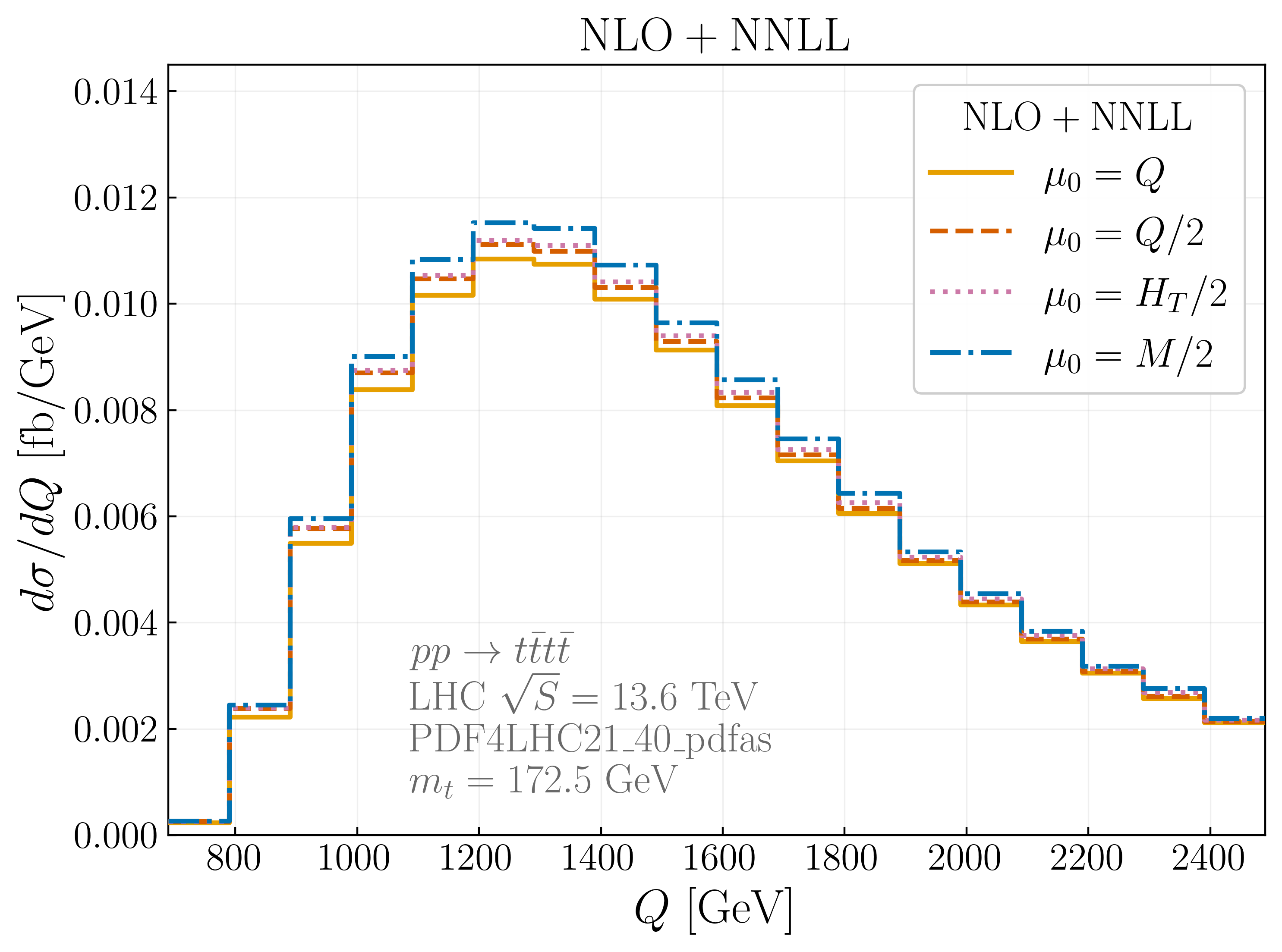}
    \caption{\it Invariant-mass distribution of the $t\bar{t}t\bar{t}$ system at NLO (left) and at NLO+NNLL (right) accuracy for several scale choices.
    }
    \label{fig:diffxs_stability}
\end{figure}

In Fig.~\ref{fig:diffxs_stability} we group together results at NLO (left) and NLO+NNLL (right) for the scale choices $\mu_0 = Q$, $Q/2$, $H_T/2$, $M/2$.
%===================================
% FIGURE BEGIN
%===================================
%===================================
% FIGURE END
%===================================
The NLO+NNLL predictions are significantly more stable with respect to the central-scale choice than the corresponding NLO results, consistently with what was already observed at the integrated level in Sec.~\ref{sec:motivations}.

\begin{figure}[t]
    \centering
    \includegraphics[width=0.47\textwidth]{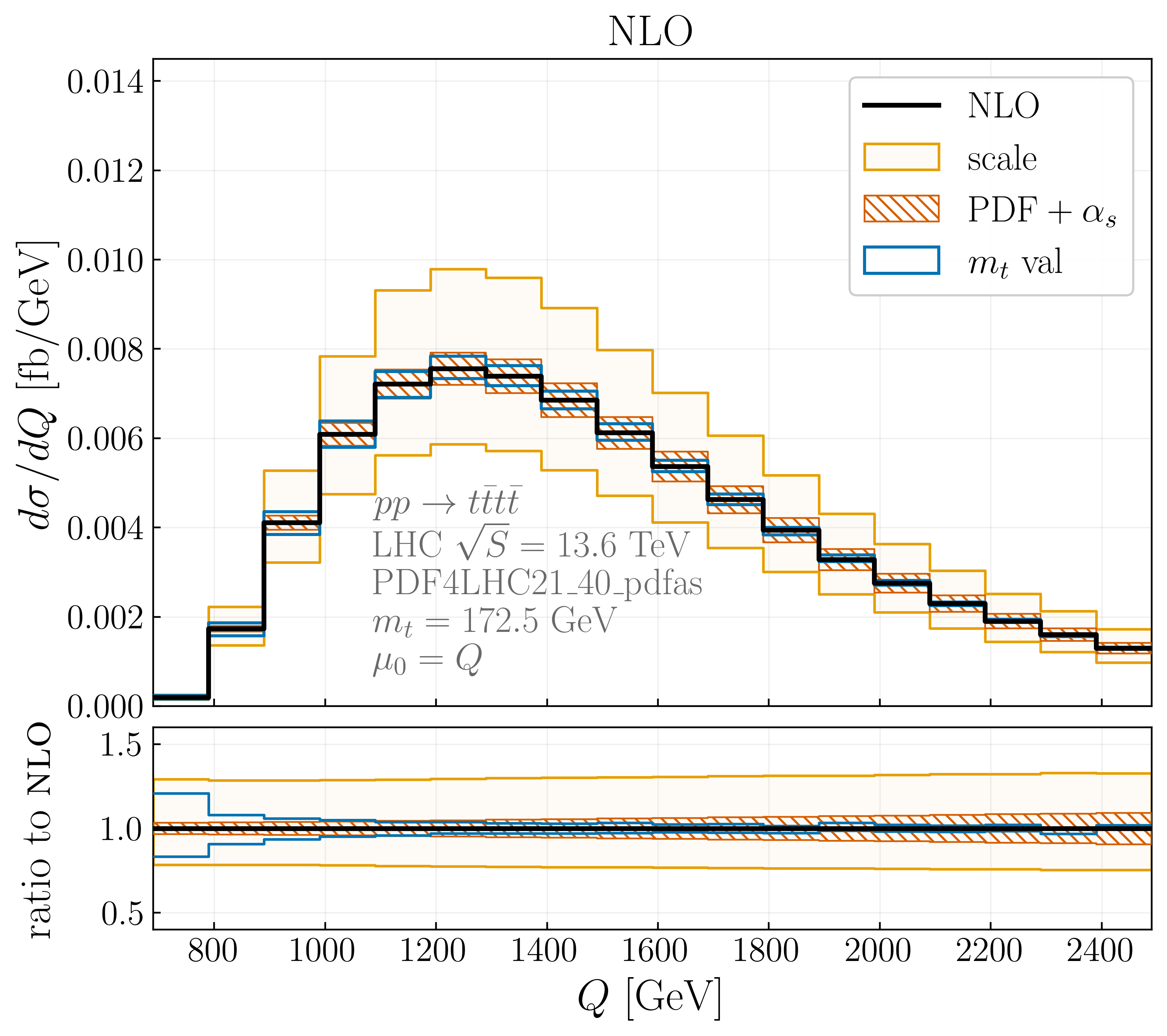}
    \includegraphics[width=0.49\textwidth]{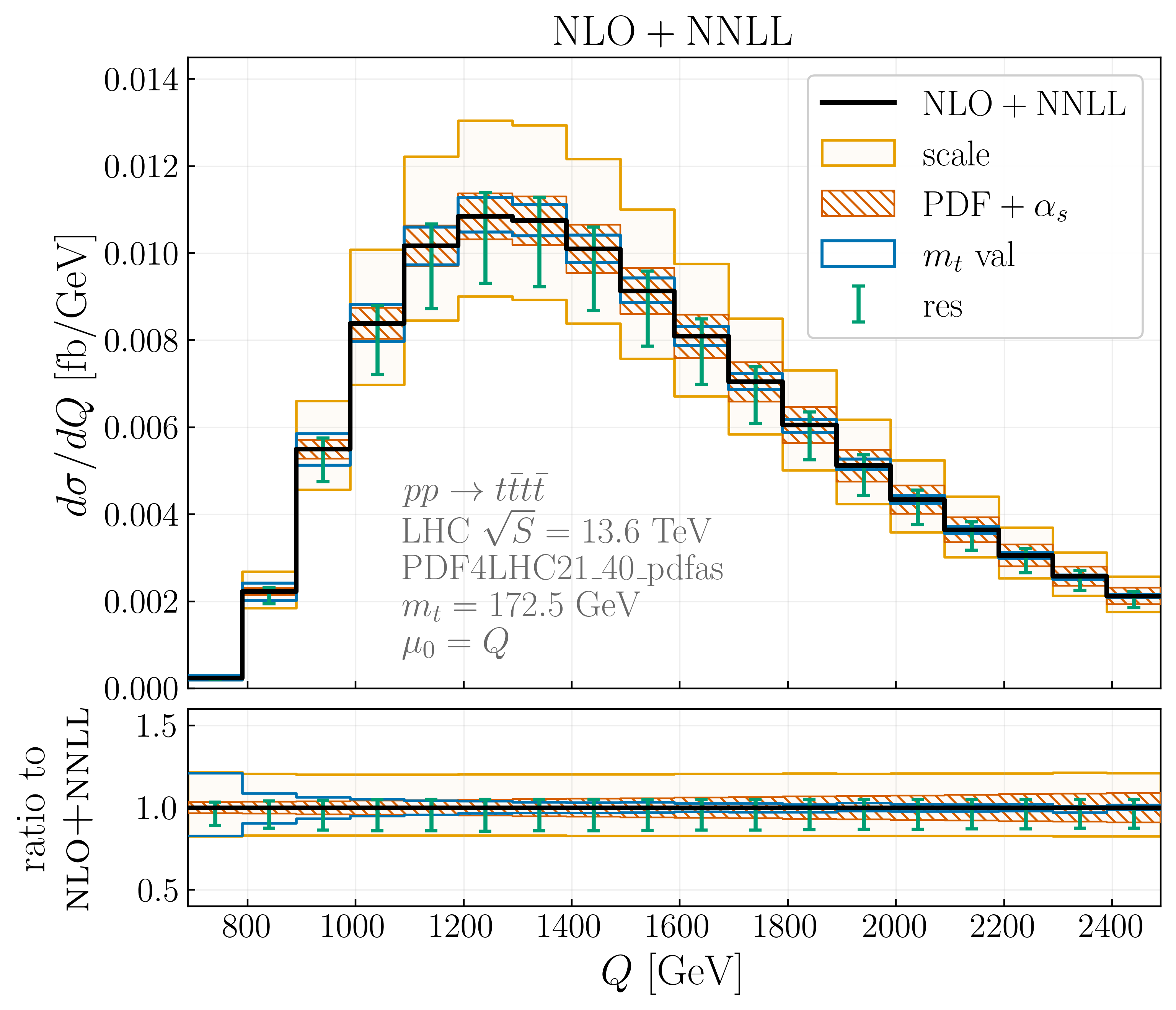}
    \caption{\it Invariant-mass distribution of the $t\bar{t}t\bar{t}$ system at NLO (left) and at NLO+NNLL (right) accuracy.
    The upper panels show the absolute distributions together with a breakdown of the sources of theoretical uncertainty, the lower panels show the distributions and uncertainties normalised bin-by-bin to the central predictions.
    }
    \label{fig:diffxs_unc}
\end{figure}

In Fig.~\ref{fig:diffxs_unc}, we investigate individual sources of theoretical uncertainty affecting the NLO (left) and NLO+NNLL (right) invariant-mass distributions for the scale choice $\mu_0=Q$, which is the natural scale for this observable. 
We do, however, note that the observations drawn here copy over to the $\mu_0 = H_T/2$ case. 
% Figure
In addition to the uncertainty from scale variation, we show the combined PDF+$\alpha_s$ uncertainty, the uncertainty associated with the top-quark pole mass, and the resummation-related uncertainty.
For each plot, the upper panel shows the absolute distribution together with the corresponding uncertainties, while the lower panel displays the relative size of each uncertainty as a function of $Q$.

We begin by discussing the NLO plot.
The dominant source of uncertainty is associated with scale variation (yellow band).
The combined PDF+$\alpha_s$ uncertainty (orange hatched band) increases slightly with $Q$.
This behaviour is consistent with the fact that larger $Q$ requires larger values of $x$, where PDFs are determined with less precision.
In contrast, the uncertainty associated with $m_t$ (blue contour) decreases with increasing $Q$.
This behaviour is expected, too, since the sensitivity to the top-quark mass is largest close to production threshold.

At NLO+NNLL accuracy, the scale uncertainty exhibits a similar dependence on $Q$ as at NLO, but the relative value is significantly reduced over the entire invariant-mass range.
The combined PDF+$\alpha_s$ uncertainty retains the same qualitative behaviour as at NLO.
Similarly, the uncertainty associated with $m_t$ remains essentially unchanged.
Additionally, at NLO+NNLL accuracy we include the resummation uncertainty (green bars).
Both the upper and lower bounds increase with $Q$ up to the peak of the distribution.
At larger invariant masses, they both decrease.
Similarly to the case of the total cross section, the power-suppressed contributions and the $N$-resummed result determine, for $\mu_0 = Q$, the lower edge of the resummation uncertainty.
The $\text{NNLL}_{+}$ definition instead determines the upper edge.

\section{Conclusions}
\label{sec:conclusions}
We have presented the first NLO+NNLL predictions for four-top-quark production at the LHC at centre-of-mass energies of $13$ and $13.6$~TeV, treating the top quarks as stable particles. 
Soft-gluon corrections were resummed at NNLL accuracy in the invariant-mass threshold formalism and matched to the complete NLO result, including both QCD and EW corrections. 
We provide results for both the total cross section and the invariant-mass distribution of the $\ftop$ system.

These predictions are supplemented by a comprehensive assessment of the theoretical uncertainties. 
In addition to the conventional scale variations, we accounted for the PDF uncertainty, the uncertainties associated with the values of $\alpha_s$ and the top-quark pole mass, as well as, for the first time for this process, the dependence on the top-quark mass renormalisation scheme. 
For our resummed predictions, we also quantify the uncertainty associated with the resummation framework itself.
To this end, we assess the impact of (partial) N$^3$LL terms and next-to-leading-power (NLP) corrections.
This goes beyond the standard practice of estimating the uncertainty of threshold-resummed predictions.
By including additional sources, we improve the reliability of the uncertainty estimate.  

Compared to the NLO, the inclusion of soft-gluon corrections leads to two main improvements.
First, the NLO+NNLL predictions exhibit a smaller scale uncertainty and a much reduced dependence on the choice of the central scale. 
The relative spread across the scale choices considered decreases from $77.3\%$ at NLO to $7.9\%$ at NLO+NNLL, confirming the stabilisation already observed at NLO+NLL$'$~\cite{vanBeekveld:2025ghw}.
Second, soft-gluon corrections substantially reduce the dependence on the top-quark mass renormalisation scheme. 
At NLO, this represents the dominant source of theoretical uncertainty, implying that previous estimates based solely on scale variations do not capture the full theoretical uncertainty associated with this process.
Once soft-gluon corrections are included up to relative $\mathcal{O}(\alpha_s^2)$, the difference between the pole and \MSbar{} results decreases for all central scales.
On the other hand, the input uncertainties (i.e.\ those associated with the PDF and the values of  $\alpha_s$ and the top-quark pole mass) are essentially unchanged by resummation. 
When all sources of theoretical uncertainty are combined, our NLO+NNLL results reduce the largest (upward) component of the NLO total uncertainty by more than a factor of two.

The breakdown of the uncertainties presented in this paper also highlights where further theoretical progress is needed.
At NLO+NNLL, one dominant source of uncertainty is coming from scale variation (about $20\%$).
The mass renormalisation scheme dependence is on equal footing for $\mu_0 = Q$, but is substantially smaller for $\mu_0 = H_T/2$.
A full NNLO calculation would be the most direct way to reduce both uncertainties, but it requires the computation of two-loop amplitudes for a $2\to4$ process involving four massive coloured particles.
On the resummation side, we find that power-suppressed contributions are numerically relevant.

Our recommended prediction for the total cross section at $13.6$~TeV, obtained with $\mu_0=H_T/2$ and the PDF4LHC21\_40\_pdfas PDF set, is
\begin{equation}
\sigma^{\rm NLO+NNLL}_{\ftop,\, 13.6\,\text{TeV}} = 12.39^{+28.0\%}_{-29.5\%}~{\rm fb}\,,
\end{equation}
where the uncertainty is taken in a conservative approach; combining all sources in quadrature gives $^{+25.0\%}_{-22.9\%}\,$.
This recommendation is motivated by the small resummation correction relative to NLO, the excellent agreement between the NLO+NNLL prediction and its truncation at relative $\mathcal{O}(\alpha_s^2)$, and the reduced mass-scheme dependence at aNNLO.
The corresponding central prediction for $\mu_0=Q$ agrees with this result within $5\%$.

At $13$~TeV, we obtain
\begin{equation}
\sigma^{\rm NLO+NNLL}_{\ftop,\, 13\,\text{TeV}} = 10.49^{+28.3\%}_{-29.5\%}~{\rm fb}\,,
\end{equation}
where the uncertainty is again conservative; combining all sources in quadrature gives $^{+25.1\%}_{-23.0\%}\,$.
This theoretical prediction is consistent with the ATLAS~\cite{ATLAS:2023ajo} and CMS~\cite{CMS:2023ftu} measurements.

% =============================================
%
\acknowledgments
We thank Federico Buccioni for providing the  colour-decomposed one-loop amplitudes in the \textsf{OpenLoops} software package, and Davide Pagani and Marco Zaro for the help in extracting EW corrections from \textsf{MG5\_aMC@NLO}. MvB is supported by the Dutch Research Council (NWO) under  project number VI.Veni.232.190. 
Part of the calculations for this publication were performed on the HPC cluster PALMA II of the University of Münster, subsidised by the DFG (INST 211/667-1).

 % =============================================

\appendix

\section{Aspects of Mellin transforms}
\label{sec:mellin}
In Sec.~\ref{sec:theory} we mentioned that the Mellin transform maps plus distributions into logarithms of the Mellin moment $N$. In this appendix, we review some theoretical aspects of Mellin transforms that are used to compute our predictions.
We start by considering the plus distributions
\begin{equation}
\label{eq:plusdistribution}
    P_k(z)\equiv \biggl[\frac{\log^k(1-z)}{1-z}\biggr]_+\;,
\end{equation}
whose Mellin transforms read
\begin{equation}
\label{eq:mellintransofrm}
    M_k(N)\equiv\int_0^1 \diff z \,z^{N-1}P_k(z) \,.
\end{equation}
The solutions to this Mellin transform can be written in terms of harmonic sums \cite{Vermaseren:1998uu,Moch:2005ba}; in the threshold limit, $N\rightarrow \infty$,  Eq.~\eqref{eq:mellintransofrm} can be expanded as \cite{Catani:1989ne,Catani:2003zt}
\begin{equation}
\label{eq:logN_polynomial}
    M_k(N) \simeq \sum_{m=0}^{k+1} a_{mk} \log^m \bar{N} + \mathcal{O}\left(1/N\right),
\end{equation}
where the $a_{mk}$ coefficients are combinations of Riemann zeta values \cite{Catani:1989ne}, and $\bar{N}\equiv Ne^{\gamma_E}$, with $\gamma_E$ being the Euler-Mascheroni constant. Throughout this work and unless otherwise specified, we made the choice of resumming directly $\log\bar{N}$ instead of $\log N$. As discussed in Ref.~\cite{vanBeekveld:2025ghw}, this choice allows to capture higher-order logarithmic contributions. 
The first terms in $k$ from \eqref{eq:logN_polynomial} are
\begin{align}
    \label{eq:mt0}
    M_0(N) & \simeq -\log \bar{N} + \mathcal{O}\left(1/N\right) \;, \\
    \label{eq:mt1}
    M_1(N) & \simeq \frac{1}{2}\log^2 \bar{N} + \frac{\zeta_2}{2} + \mathcal{O}\left(1/N\right) \;, \\
    \label{eq:mt2}
    M_2(N) & \simeq -\frac{1}{3}\log^3 \bar{N} - \zeta_2 \log \bar{N} -\frac{2}{3}\zeta_3 + \mathcal{O}\left(1/N\right) \;, \\
    \label{eq:mt3}
    M_3(N) & \simeq \frac{1}{4}\log^4 \bar{N} + \frac{3}{2}\zeta_2 \log^2 \bar{N} + 2 \zeta_3 \log \bar{N} + \frac{3}{4}\zeta_2^2 + \frac{3}{2}\zeta_4 + \mathcal{O}\left(1/N\right) \;.
\end{align}

\subsection{Subleading \texorpdfstring{$1/N$}{1/N} contributions from the Mellin transform}
\label{sec:LL1oN}
We now want to move beyond the leading-power approximation used in Eq.~\eqref{eq:logN_polynomial} and compute the leading $1/N$ contribution. To this end, we consider only the LL contribution in Eq.~\eqref{eq:logN_polynomial}, i.e. the one containing the highest logarithmic power,
\begin{equation}
\label{eq:logN_polynomial_LL}
    M_k(N) \simeq M^{\rm LL}_k(N) + \mathcal{O}(\text{NLL})\, + \mathcal{O}\left(1/N\right)\,,
\end{equation}
where 
\begin{equation} \label{eq:mellin-integral-LL}
    M^{\rm LL}_k(N) = \frac{(-1)^{k+1}}{k+1} \log^{k+1} \bar{N}
\end{equation}
is the LL contribution to the Mellin transform of index $k$, and $\mathcal{O}(\text{NLL})$ indicates terms that contribute only from NLL accuracy, starting from $\log^k \bar{N}$. To get the $1/N$ contribution in Eq.~\eqref{eq:logN_polynomial_LL}, which we will call ${\rm LL}_{1/N}$--accurate from now on, one needs to expand the harmonic sums coming from Eq.~\eqref{eq:mellintransofrm} retaining $1/N$ terms. Subleading terms in Eqs.~\eqref{eq:mt0}--\eqref{eq:mt3} are:
\begin{align}
\label{eq:mt0_LL1oN}
M_0(N) &= - \log \bar{N} + \frac{1}{2N} + \mathcal{O}\left({1}/{N^2}\right) \;, \\ 
\label{eq:mt1_LL1oN}
M_1(N) &= \frac{1}{2}\log^2 \bar{N} + \frac{\zeta_2}{2}  \nonumber \\
&\quad - \frac{1}{2N}\left(\log \bar{N} + 1\right) + \mathcal{O}\left(1/N^2\right) \;, \\ 
\label{eq:mt2_LL1oN}
M_2(N) &= -\frac{1}{3}\log^3 \bar{N} - \zeta_2 \log \bar{N} - \frac{2\zeta_3}{3} \nonumber \\
&\quad + \frac{1}{2N}\left(\log^2 \bar{N} + 2\log \bar{N} + \zeta_2\right) + \mathcal{O}\left(1/N^2\right) \;, \\
\label{eq:mt3_LL1oN}
M_3(N) &= \frac{1}{4}\log^4 \bar{N} + \frac{3\zeta_2}{2}\log^2 \bar{N} + 2\zeta_3 \log \bar{N} + \frac{3}{4}\zeta_2^2 + \frac{3}{2}\zeta_4 \nonumber \\ 
 &\quad - \frac{1}{2N}\left(\log^3 \bar{N} + 3\log^2 \bar{N} + 3\zeta_2\log \bar{N} + 2\zeta_3 + 3\zeta_2\right) + \mathcal{O}\left(1/N^2\right)\;. 
\end{align}
It is thus straightforward to get the result as the recursion relation
\begin{equation}
    \quad M_k(N) \simeq M_k^{\rm LL}(N)+\frac{1}{2N}\,k\,M_{k-1}^{\rm LL}(N)-\frac{1}{2N}\,k(k-1)\,M_{k-2}^{\rm LL}(N)+\mathcal{O}(\text{NLL})+\mathcal{O}\left({1}/{N^2}\right) \;,
\end{equation}
with $k\geq2$. We note that, since $M_k^{\rm LL}\sim \log^{k+1}N$, the first term is the usual LL leading-power contribution, the second is the ${\rm LL}_{1/N}$ term, which scales as $\log^{k}\bar{N}/N$, and the last term, as it scales as $\log^{k-1}N/N$, is actually a ${\rm NLL}_{1/N}$ contribution, hence we can neglect it for the present purpose. Thus, 
\begin{equation}
    \quad M_k(N) \simeq M_k^{\rm LL}(N)+\frac{1}{2N}\,k\,M_{k-1}^{\rm LL}(N) + \mathcal{O}(\text{NLL})\, + \mathcal{O}\left(1/N^2\right) \;,
\end{equation}
from which we can easily read the ${\rm LL}_{1/N}$ contribution,
\begin{align}
\begin{split} \label{eq:mellin-integral-LL1oN}
    M_k^{{\rm LL}_{1/N}}(N)&=\frac{1}{2N}\,k\,M_{k-1}^{\rm LL}(N) \\
    &=\frac{1}{2N}(-1)^{k}\log^k \bar{N} \;.
\end{split}
\end{align}

\subsection{Leading-logarithmic \texorpdfstring{$1/N$}{1/N} correction to the jet function}
\label{sec:jetf_LL1oN}
As an application of what we have just discussed, we compute the $\text{LL}_{1/N}$ correction to the $g_1(\lambda)$ function of Eq.~\eqref{eq:collinearfunctions}. The LL jet function, keeping the first $\mathcal{O}(1/N)$ correction, is
\begin{equation}
    \log\Delta^{{\rm LL+LL}_{1/N}}_i(N) = \frac{1}{\alpha_s}\, \left(g^{(1)}(\lambda) + \frac{1}{N}\tilde{g}^{(1)}(\lambda)\right).
\end{equation}
The computation of $\tilde{g}^{(1)}(\lambda)$ is analogous to that of ${g}^{(1)}(\lambda)$, but using, instead of Eq.~\eqref{eq:mellin-integral-LL}, the $\text{LL}_{1/N}$ term, Eq.~\eqref{eq:mellin-integral-LL1oN}.

We start with the calculation of the LL jet function ${g}^{(1)}(\lambda)$ to set up the notation. It is derived from the Sudakov radiative factor (see e.g.\ Ref.~\cite{Catani:2003zt}): 
\begin{equation}\label{eq:Delta}
\Delta(N) = \exp\left\{\int_0^1 dz\,\frac{z^{N-1}-1}{1-z}\left[\int^{(1-z)^2 Q^2}_{\mu_F^2}\frac{dq^2}{q^2}A(\alpha_s(q^2))
+ D(\alpha_s((1-z)^2Q^2))\right]\right\}\;,
\end{equation}
where we can write $A(\alpha_s)$ and $D(\alpha_s)$ in powers of $\alpha_s/\pi$, and their expansions start, respectively, at $\mathcal{O}(\alpha_s)$ and $\mathcal{O}(\alpha_s^2)$.
To get the LL contribution, we take the $\mathcal{O}(\alpha_s)$ part of (\ref{eq:Delta}), so only the $A^{(1)}$ term:
\begin{equation}\label{eq:G1-start}
g^{(1)} = \alpha_s \int_0^1dz\,\frac{z^{N-1}-1}{1-z}\int^{(1-z)^2Q^2}_{\mu_F^2}\frac{dq^2}{q^2}\,\frac{\alpha_s}{\pi}A^{(1)}\frac{1}{1+b_0\alpha_s\log(q^2/\mu_R^2)}\;.
\end{equation}
The inner integral can be solved and expanded in $\alpha_s$ neglecting $z$-independent $\mathcal{O}(\alpha_s)$ terms, as they will contribute in Eq.~\eqref{eq:G1-start} at most as $\alpha_s\log N$ after the Mellin integration, so they are at most NLL accurate.
Then, we get:
\begin{equation}
g^{(1)} = \alpha_s\,\frac{A^{(1)}}{\pi b_0}\int_0^1dz\;\frac{z^{N-1}-1}{1-z}\log\!\big(1+2b_0\alpha_s\log(1-z)\big)\;,
\end{equation}
and we can use the Taylor expansion of the logarithm to obtain 
\begin{equation} \label{eq:G1-mellin-integral}
g^{(1)} = \alpha_s\,\frac{A^{(1)}}{\pi b_0}\sum_{k=1}^\infty(-1)^{k+1}\frac{(2b_0\alpha_s)^k}{k}\int_0^1dz\;\frac{z^{N-1}-1}{1-z}\log^k(1-z).
\end{equation}
The integral in Eq.~\eqref{eq:G1-mellin-integral} is the Mellin transform of the plus distribution $P_k(z)$, hence we can use the leading-logarithmic solution, Eq.~\eqref{eq:mellin-integral-LL}, to get
\begin{equation}
g^{(1)} = \alpha_s\,\frac{A^{(1)}}{\pi b_0}\sum_{k=1}^\infty\frac{(2b_0\alpha_s)^k}{k(k+1)}\log^{k+1}\bar{N},
\end{equation}
and it is convenient to use $\lambda=\alpha_s b_0 \log \bar{N}$ to get
\begin{equation}
g^{(1)}(\lambda) = \lambda \frac{A^{(1)}}{\pi b_0^2}\sum_{k=1}^\infty\frac{(2\lambda)^k}{k(k+1)}\;.
\end{equation}
We can now resum the series to get to the common form 
\begin{equation}\label{eq:g1-final}
g^{(1)}(\lambda) = \frac{A^{(1)}}{2\pi b_0^2}\Big[2\lambda+(1-2\lambda)\log(1-2\lambda)\Big]\, .
\end{equation}

To get the $\text{LL}_{1/N}$ contribution, $\tilde{g}^{(1)}(\lambda)$, we can start again from Eq.~\eqref{eq:G1-mellin-integral}, but now keep also the leading $1/N$ contribution in the expansion of $M_k(N)$, see Eq.~\eqref{eq:mellin-integral-LL1oN}. This leads to
\begin{equation}
    \tilde{g}^{(1)}=-\alpha_s\,\frac{A^{(1)}}{\pi b_0}\frac{1}{2}\sum_{k=1}^\infty \frac{(2b_0\alpha_s)^k}{k}\log^k \bar{N}\;,
\end{equation}
and the series can be resummed to get the $\text{LL}_{1/N}$ contribution,
\begin{equation}
     \tilde{g}^{(1)}=\alpha_s\,\frac{A^{(1)}}{2\pi b_0} \log(1-2\lambda) \;.
\end{equation}

\subsection{Analytical inversion of Mellin transforms}
\label{sec:inversemellin}
In the calculation of approximate-NNLO results, Eq.~\eqref{eq:aNNLO}, we can analytically invert the Mellin transform of the relative-order $\mathcal{O}(\alpha_s^2)$ corrections. To do so, we use the fact that every power of $\log \bar{N}$ comes from Eqs.~\eqref{eq:mt0}--\eqref{eq:mt3}, hence it is easy to get the inversion rules:
\begin{align} 
    1 \longleftrightarrow  &\delta(1-z)\;, \label{eq:mtinv0}\\
    \log \bar{N} \longleftrightarrow  &- P_0(z)\;, \label{eq:mtinv1}\\
    \log^2 \bar{N} \longleftrightarrow  &2 P_1(z) - \zeta_2 \delta(1-z)\;, \label{eq:mtinv2}\\
    \log^3 \bar{N} \longleftrightarrow  &-3 P_2(z) + 3\zeta_2 P_0(z) - 2 \zeta_3 \delta(1-z)\;, \label{eq:mtinv3}\\
    \log^4 \bar{N} \longleftrightarrow  &4 P_3(z) -12 \zeta_2 P_1(z) + 8 \zeta_3 P_0(z) +3 \left(\zeta_2^2 - 2\zeta_4\right) \delta(1-z)\;. \label{eq:mtinv4}
\end{align}
This method has the advantage that it captures exactly all the subleading $1/N$ terms coming from the Mellin transform.

\section{Soft anomalous dimension}
\label{sec:sad}
In this appendix, we collect the one- and two-loop soft anomalous dimension formulae entering our calculation\footnote{To be consistent with the expansion of the soft anomalous dimension, Eq.~\eqref{eq:SADexpansion}, also all its ingredients are expanded in $\alpha_s/\pi$, rather than in $\alpha_s/4\pi$ as done in Ref.~\cite{Becher:2009kw,Ferroglia:2009ep,Ferroglia:2009ii}.}(App.~\ref{sec:sad_formulae}), discuss the presence of Coulomb singularities when two or more final-state heavy quarks are produced with vanishing relative velocity (App.~\ref{sec:coulomb}), and discuss their treatment in the present work (App.~\ref{sec:coulomb_implementation}). We consider a generic $2\to n$ process with a massless initial state ($q\bar{q}$ or $gg$) and $n$ heavy (anti)quarks in the final state. We can recover the specific case of $\ftop$ production by setting $n=4$.

\subsection{One- and two-loop soft anomalous dimensions}
\label{sec:sad_formulae}
Throughout the discussion, we use the convention of lowercase indices $i,j\in\{1,2\}$ to label massless initial-state partons and uppercase indices $I,J,K$ to label the massive final-state quarks, with $m_I$ the mass of the quark $I$.  The kinematic dependence enters through the invariants $s_{12}=2\,p_1\cdot p_2+\mathrm{i}0$ and $s_{iJ}=-2\,p_i\cdot p_J+\mathrm{i}0$, and through the cusp angle $\beta_{IJ}$, defined by
\begin{equation}
\label{eq:coshbeta}
    \cosh\beta_{IJ}\equiv-\frac{p_I\cdot p_J}{m_I\,m_J}-\mathrm{i}0\;.
\end{equation}
The $-\mathrm{i}0$ prescription selects the solution below the branch cut, $\beta_{IJ}=b_{IJ}-\mathrm{i}\pi$ with $b_{IJ}$ real and positive.

\paragraph{One loop.}
The one-loop soft anomalous dimension reads~\cite{Kidonakis:1997gm, Kidonakis:1998nf, Becher:2009kw,Ferroglia:2009ep,Ferroglia:2009ii}
\begin{align}
\label{eq:SAD1loop}
\begin{split}
    {\bf\Gamma}^{(1)}_{2\to n}
    &=\textbf{T}_{1}\cdot\textbf{T}_{2}\,\gamma^{(0)}_{\text{cusp}}\log\left(\frac{\mu^2}{-s_{12}}\right)
    +\left(\gamma_1^{(0)}+\gamma_2^{(0)}\right)\mathbf{1}+n\,\gamma_Q^{(0)}\,\mathbf{1}\\
    &\quad-\sum_{I<J}\textbf{T}_{I}\cdot\textbf{T}_{J}\,\gamma^{(0)}_{\text{cusp}}(\beta_{IJ})
    +\sum_{i}\sum_{J}\textbf{T}_{i}\cdot\textbf{T}_{J}\,\gamma^{(0)}_{\text{cusp}}\log\left(\frac{m_J\,\mu}{-s_{iJ}}\right),
\end{split}
\end{align}
where $\textbf{T}_i$ and $\textbf{T}_I$ are the colour-insertion operators~\cite{BCM:1983mvz, Catani:1998bh, CataniSeymour:1996jh} for the massless particle $i$ and the massive one $I$, respectively, and $\mathbf{1}$ is the identity in colour space.
The one-loop anomalous dimensions of massless quarks and gluons are, respectively,
\begin{equation}
    \gamma_q^{(0)}=-\frac{3}{4} \,C_F\;,\qquad
    \gamma_g^{(0)}=-\frac{11}{12}\,C_A+\frac{1}{3}\,T_F\,n_f\;,
\end{equation}
and that of a massive quark is
\begin{equation}
    \gamma_Q^{(0)}=-\frac{1}{2}\,C_F\;.
\end{equation}
The one-loop massive cusp anomalous dimension is
\begin{equation}
\label{eq:cuspmass}
    \gamma^{(0)}_{\text{cusp}}(\beta_{IJ})=\gamma^{(0)}_{\text{cusp}}\,\beta_{IJ}\coth\beta_{IJ}\;,
\end{equation}
where $\gamma^{(0)}_{\text{cusp}}=1$ is the one-loop massless cusp anomalous dimension.

\paragraph{Two loops.}
The two-loop soft anomalous dimension reads~\cite{Becher:2009kw,Ferroglia:2009ep,Ferroglia:2009ii}
\begin{align}
\label{eq:SAD2loop}
\begin{split}
    {\bf\Gamma}^{(2)}_{2\to n}
    &=
    \textbf{T}_{1}\cdot\textbf{T}_{2}\,\gamma^{(1)}_{\text{cusp}}\log\left(\frac{\mu^2}{-s_{12}}\right)
    +\left(\gamma_1^{(1)}+\gamma_2^{(1)}\right)\mathbf{1} +n\,\gamma_Q^{(1)}\,\mathbf{1}\\
    &\quad-\sum_{I<J}\textbf{T}_{I}\cdot\textbf{T}_{J}\,\gamma^{(1)}_{\text{cusp}}(\beta_{IJ})
    +\sum_{i}\sum_{J}\textbf{T}_{i}\cdot\textbf{T}_{J}\,\gamma^{(1)}_{\text{cusp}}\log\left(\frac{m_J\,\mu}{-s_{iJ}}\right)\\
    &\quad+\sum_{\substack{I,J,K\\ \text{distinct}}}\mathrm{i}f^{abc}\,\textbf{T}^a_{I}\textbf{T}^b_{J}\textbf{T}^c_{K}\,F_1(\beta_{IJ},\beta_{JK},\beta_{KI})\\
    &\quad+\sum_{I\neq J}\sum_{k}\mathrm{i}f^{abc}\,\textbf{T}^a_{I}\textbf{T}^b_{J}\textbf{T}^c_{k}\,f_2(\beta_{IJ},s_{kI},s_{kJ})\;,
\end{split}
\end{align}
with the same index conventions as in Eq.~\eqref{eq:SAD1loop}. The two-loop anomalous dimensions of massless quarks and gluons are, respectively (see, e.g., Ref.~\cite{Becher:2009qa})
\begin{equation}
\begin{split}
    \gamma_q^{(1)}&=C_F^2\left(-\frac{3}{32}+\frac{\pi^2}{8}-\frac{3}{2}\zeta_3\right)
    +C_F\,C_A\left(-\frac{961}{864}-\frac{11\pi^2}{96}+\frac{13}{8}\zeta_3\right)
    +C_F\,T_F\,n_f\left(\frac{65}{216}+\frac{\pi^2}{24}\right),\\
    \gamma_g^{(1)}&=C_A^2\left(-\frac{173}{108}+\frac{11\pi^2}{288}+\frac{1}{8}\zeta_3\right)
    +C_A\,T_F\,n_f\left(\frac{16}{27}-\frac{\pi^2}{72}\right)
    +\frac{1}{4}\,C_F\,T_F\,n_f\;.
\end{split}
\end{equation}
The heavy-quark anomalous dimension is
\begin{equation}
    \gamma_Q^{(1)}=-C_F\,C_A\left(\frac{49}{72}-\frac{\pi^2}{24}+\frac{1}{4}\zeta_3\right)+\frac{5}{18}\,C_F\,T_F\,n_f\;.
\end{equation}
The two-loop massive cusp anomalous dimension reads
\begin{align}
\label{eq:cuspmass2}
\begin{split}
    \gamma^{(1)}_{\text{cusp}}(\beta)
    &=\gamma^{(1)}_{\text{cusp}}\,\beta\coth\beta \\
    &\quad+\frac{C_A}{2}\,\Bigg\{\frac{\pi^2}{6}+\zeta_3+\beta^2
    +\coth^2\beta\left[\mathrm{Li}_3\big(e^{-2\beta}\big)+\beta\,\mathrm{Li}_2\big(e^{-2\beta}\big)-\zeta_3+\frac{\pi^2}{6}\,\beta+\frac{\beta^3}{3}\right]\\
    &\quad+\coth\beta\left[\mathrm{Li}_2\big(e^{-2\beta}\big)-2\beta\ln\big(1-e^{-2\beta}\big)-\frac{\pi^2}{6}\,(1+\beta)-\beta^2-\frac{\beta^3}{3}\right]\Bigg\}\;,
\end{split}
\end{align}
where the two-loop massless cusp anomalous dimension is
\begin{equation}
    \gamma^{(1)}_{\text{cusp}}=\left(\frac{67}{36}-\frac{\pi^2}{12}\right)C_A-\frac{5}{9}\,T_F\,n_f\,.
\end{equation}
The functions $F_1$ and $f_2$ describe three-parton correlators, respectively among three massive quarks and among two massive quarks and one massless parton. They are given by~\cite{Becher:2009kw,Ferroglia:2009ep,Ferroglia:2009ii}
\begin{align}
    F_1(\beta_{IJ},\beta_{JK},\beta_{KI})&=\frac{1}{12}\sum_{\substack{L,M,N \\ \in\{I,J,K\}}}\varepsilon_{LMN}\;g(\beta_{LM})\;\beta_{NL}\coth\beta_{NL}\;,\label{eq:F1def}\\
    f_2(\beta_{IJ},s_{kI},s_{kJ})&=-\frac{1}{4}\,g(\beta_{IJ})\log\left(\frac{-m_I\,s_{kJ}}{-m_J\,s_{kI}}\right),\label{eq:f2def}
\end{align}
where the sum in Eq.~\eqref{eq:F1def} runs over the permutations $(L,M,N)$ of $(I,J,K)$, $\varepsilon_{LMN}$ is the sign of the permutation, and
\begin{equation}
    g(\beta)=\coth\beta\left[\beta^2+2\beta\log\big(1-e^{-2\beta}\big)-\mathrm{Li}_2\big(e^{-2\beta}\big)+\zeta_2\right]-\beta^2-\zeta_2\;.
\end{equation}

\subsection{Coulomb singularities}
\label{sec:coulomb}

Divergences arise in the soft anomalous dimensions of App.~\ref{sec:sad} when a subset of the final-state coloured particles is produced with zero relative velocity. These singular contributions come from Coulomb-enhanced terms related to virtual gluon exchanges between slowly moving particles \cite{Czakon:2009zw,Beneke:2009rj,Beneke:2010da}. These Coulomb corrections, in the case of heavy-particle pair production, have been proven to factorise from the hard and soft functions \cite{Beneke:2010da} and they can be resummed~\cite{Fadin:1990wx,Catani:1996dj,Beneke:2010da,Kulesza:2009kq}. Resummation of Coulomb corrections for four-top production is beyond the scope of this work, but they are accounted for at fixed order, as part of the NLO contributions.
However, Coulomb-enhanced terms still appear in our calculation, and in particular in the anomalous dimension, at both one and two loops.
In the following, we briefly illustrate how we dealt with this at one-loop level in Ref.~\cite{vanBeekveld:2025ghw}, and show how that approach generalises to the two-loop anomalous dimension needed at NNLL accuracy. 

\paragraph{One loop.}
The dependence of the one-loop soft anomalous dimension, Eq.~\eqref{eq:SAD1loop}, on $\beta_{IJ}$ enters through the massive cusp anomalous dimension of Eq.~\eqref{eq:cuspmass}, which develops a pole as $b_{IJ}\to0$:
\begin{equation}
\label{eq:cuspmassexpansion}
    \beta_{IJ}\coth\beta_{IJ}\isequiv{b_{IJ}\to0}\frac{(-\mathrm{i}\pi)}{b_{IJ}}+1+\mathcal{O}(b_{IJ})\;.
\end{equation}
Isolating the terms of ${\bf\Gamma}^{(1)}_{2\to n}$ that are relevant for the discussion, we find
\begin{equation}
\label{eq:sad1_TITJ}
    {\bf\Gamma}^{(1)}_{2\to n}\supset-\textbf{T}_I\cdot\textbf{T}_J\,\gamma^{(0)}_{\text{cusp}}(\beta_{IJ})+n\,\gamma_Q^{(0)}\,\mathbf{1}
    \isequiv{b_{IJ}\to0}{\bf C}^{(0)}_{IJ}(b_{IJ})-\textbf{T}_I\cdot\textbf{T}_J\,\gamma^{(0)}_{\text{cusp}}+n\,\gamma_Q^{(0)}\,\mathbf{1}\;,
\end{equation}
where ${\bf C}^{(0)}_{IJ}(b_{IJ})$ is the Coulomb pole.
The soft anomalous dimension is determined by the UV poles of the soft function in dimensional regularisation, and the limit $\epsilon=2-d/2\to0$ does not commute with the Coulomb limit $b_{IJ}\to 0$ \cite{Beneke:2009rj,Czakon:2009zw,vanBeekveld:2025ghw}. If the UV poles are extracted for a generic kinematic configuration (at fixed $b_{IJ}>0$), Coulomb-enhanced terms are present and are therefore exponentiated by the renormalisation-group evolution together with the genuinely soft contributions. If instead the Coulomb limit is taken first, the resulting soft anomalous dimension is free of Coulomb singularities by construction.

This is in agreement with the physical picture in which soft gluons cannot resolve two heavy quarks with vanishing relative velocity, and couple only to their total colour charge~\cite{Bonciani:1998vc,Beneke:2009rj,Czakon:2009zw}. If quarks $I$ and $J$, in the representations $R_I$ and $R_J$, are produced at rest relative to each other, soft gluons couple to an effective particle $(IJ)$ in the representation $R_I\otimes R_J$, with colour generator $\textbf{T}_{IJ}=\textbf{T}_I+\textbf{T}_J$ and momentum $p_I+p_J$. The soft anomalous dimension then reduces to that of an effective $2\to(n-1)$ process, with $(n-1)$ final-state particles: $(n-2)$ massive quarks and one effective particle $(IJ)$ in the tensor product representation.
The anomalous dimension of the particle $(IJ)$ follows from Casimir scaling,
\begin{equation}
\label{eq:cuspIJ0}
    {\boldsymbol\gamma}^{(0)}_{IJ}=\textbf{T}_{IJ}^2\,\frac{\gamma^{(0)}_{Q}}{C_F}\;.
\end{equation}
Thus, using the definition of $\textbf{T}_{IJ}$ and $\gamma^{(0)}_Q=-C_F\,\gamma^{(0)}_{\text{cusp}}/2$, Eq.~\eqref{eq:sad1_TITJ} can be rewritten as~\cite{Abreu:2022cco}
\begin{equation}
\label{eq:sad1_TIJ}
    {\bf\Gamma}^{(1)}_{2\to n}\supset-\textbf{T}_I\cdot\textbf{T}_J\,\gamma^{(0)}_{\text{cusp}}(\beta_{IJ})+n\,\gamma_Q^{(0)}\,\mathbf{1}
    \isequiv{b_{IJ}\to0}{\bf C}^{(0)}_{IJ}(b_{IJ})+{\boldsymbol\gamma}^{(0)}_{IJ}+(n-2)\,\gamma_Q^{(0)}\,\mathbf{1}\;.
\end{equation}
The right-hand side of Eq.~\eqref{eq:sad1_TIJ} contains, apart from the Coulomb pole, exactly the expected terms of the one-loop soft anomalous dimension for the aforementioned effective $2\to(n-1)$ process:
\begin{equation} \label{eq:sad1_TIJ_reduced}
    {\bf\Gamma}^{(1)}_{2\to(n-1)}\supset{\boldsymbol\gamma}^{(0)}_{IJ}+(n-2)\,\gamma_Q^{(0)}\,\mathbf{1}\;.
\end{equation}
Note that the remaining terms not included in Eqs.~\eqref{eq:sad1_TITJ}--\eqref{eq:sad1_TIJ} are either independent of $I$ and $J$, or regular in the Coulomb limit. Since in this limit, $p_I/m_I\simeq p_J/m_J$, $\beta_{IK} \simeq \beta_{JK}$ and $s_{kI}/m_I \simeq s_{kJ}/m_J$, these  terms combine automatically into the corresponding terms for a single particle with colour charge $\textbf{T}_{IJ}$ and momentum $p_I+p_J$. Those terms are the ones entering the reduced soft anomalous dimension of Eq.~\eqref{eq:sad1_TIJ_reduced}.

The same construction extends to any subset of particles produced at rest; when \emph{all} final-state particles are at rest (the absolute-mass threshold limit), the soft anomalous dimension is diagonal in an appropriate colour basis \cite{vanBeekveld:2022hty}, again matching the picture of soft gluons resolving only the total colour charge of the final-state system in this limit.

\paragraph{Two loops.}
At two loops, the interplay between soft and Coulomb singularities becomes more complicated: from the general expression of the two-loop soft anomalous dimension, Eq.~\eqref{eq:SAD2loop}, it can be seen that non-trivial interferences occur between Coulomb poles and zeroes in the two-loop soft correlators~\cite{Ferroglia:2009ep, Ferroglia:2009ii}. Nevertheless, taking the threshold limit first, exactly as at one loop, again separates the Coulomb terms from the soft anomalous dimension, as shown explicitly for heavy-quark pair production at two loops~\cite{Czakon:2009zw,Beneke:2009rj}. The terms of ${\bf\Gamma}^{(2)}_{2\to n}$ affected by the Coulomb limit are
\begin{align}
\label{eq:sad2_TITJ}
\begin{split}
    {\bf\Gamma}^{(2)}_{2\to n}\supset\;&-\textbf{T}_I\cdot\textbf{T}_J\,\gamma^{(1)}_{\text{cusp}}(\beta_{IJ})+n\,\gamma_Q^{(1)}\,\mathbf{1}
    +\sum_{K\neq I,J}\mathrm{i}f^{abc}\,\textbf{T}^a_{I}\textbf{T}^b_{J}\textbf{T}^c_{K}\,F_1(\beta_{IJ},\beta_{JK},\beta_{KI})\\
    &+\sum_{k}\mathrm{i}f^{abc}\,\textbf{T}^a_{I}\textbf{T}^b_{J}\textbf{T}^c_{k}\,f_2(\beta_{IJ},s_{kI},s_{kJ})\;,
\end{split}
\end{align}
with $F_1$ and $f_2$ given in Eqs.~\eqref{eq:F1def}--\eqref{eq:f2def}. Taking the Coulomb limit first, these terms are replaced by their counterparts in the effective $2\to(n-1)$ process,
\begin{equation}
\label{eq:sad2_TIJ}
    {\bf\Gamma}^{(2)}_{2\to(n-1)}\supset{\boldsymbol\gamma}^{(1)}_{IJ}+(n-2)\,\gamma_Q^{(1)}\,\mathbf{1}\;,
\end{equation}
where the two-loop anomalous dimension of $(IJ)$ again follows from Casimir scaling,
\begin{equation}
\label{eq:cuspIJ1}
    {\boldsymbol\gamma}^{(1)}_{IJ}=\textbf{T}_{IJ}^2\,\frac{\gamma^{(1)}_{Q}}{C_F}\;.
\end{equation}
Note that three-parton correlators involving both $I$ and $J$ have no counterpart in Eq.~\eqref{eq:sad2_TIJ}: from the point of view of soft gluons, in the effective process $I$ and $J$ are a single leg, and the corresponding soft contributions are contained in the two-loop (cusp) anomalous dimensions involving one of these legs. Two-parton correlators involving only one of $I$ and $J$ combine into those of $(IJ)$, as at one loop. The construction again extends directly to larger subsets of final-state quarks at rest.

\subsection{Numerical implementation}
\label{sec:coulomb_implementation}

Rather than constructing the reduced soft anomalous dimension separately for every configuration, in our implementation we use the general $2\to n$ expressions of App.~\ref{sec:sad} over the whole phase space and switch to the effective ones in a small neighbourhood of each Coulomb limit. To this end, we introduce a small threshold parameter $\delta$ and replace the massive cusp anomalous dimension at one and two loops ($k=0,1$) by
\begin{equation}
\label{eq:cuspmass2reg}
    \gamma^{(k)}_{\text{cusp}}(\beta_{IJ},\delta)=
    \begin{cases}
        \gamma^{(k)}_{\text{cusp}}(\beta_{IJ}) & \text{if } b_{IJ}\geq\delta\;,\\[4pt]
        -2\,\gamma^{(k)}_{Q}/C_F & \text{if } b_{IJ}<\delta\;.
    \end{cases}
\end{equation}
For $b_{IJ}\geq\delta$ this reproduces the soft anomalous dimension of the full $2\to n$ process. For $b_{IJ}<\delta$, since $-\textbf{T}_I\cdot\textbf{T}_J\,(-2\,\gamma^{(k)}_Q/C_F)+2\,\gamma^{(k)}_Q\,\mathbf{1}={\boldsymbol\gamma}^{(k)}_{IJ}$, we are effectively replacing the particles $I$ and $J$ with the effective particle $(IJ)$, as in Eqs.~\eqref{eq:sad1_TIJ} and~\eqref{eq:sad2_TIJ}.
The one-loop prescription coincides with the one used for NLL and NLL$'$ resummation in Ref.~\cite{vanBeekveld:2025ghw}, while the two-loop prescription is required at NNLL accuracy. The prescription extends in the same way when a larger subset of final-state quarks is produced at rest.

We have validated this approach against Refs.~\cite{Beneke:2009rj,Czakon:2009zw}, where the one- and two-loop soft anomalous dimensions for a heavy-quark pair produced at threshold were obtained, and find full agreement.

\section{Supplementary results}
\label{sec:suppl-res}
In Sec.~\ref{sec:main-res}, we presented our main results together with estimates of the various theoretical uncertainties considered in this work.
Among these, the uncertainty associated with the top-quark mass renormalisation scheme is estimated for the NLO and NLO+NNLL predictions by applying the relative uncertainties obtained at NLO$_{\text{QCD}}$ and aNNLO$_{\text{QCD}}$, respectively.
The mass-scheme uncertainties at NLO$_{\text{QCD}}$ and aNNLO$_{\text{QCD}}$ are each estimated from an envelope of four cross-section values.
The values entering these envelopes are reported in Tab.~\ref{tab:mass-scheme-central-13p6TeV} for the two central scale choices $\mu_0=Q$ and $\mu_0=H_T/2$.
%===========================================================
% Table envelope mass-scheme dependence
%===========================================================
\begin{table}[t]
\centering
\renewcommand{\arraystretch}{1.2}
\setlength{\tabcolsep}{4.5pt}
\sisetup{retain-explicit-plus}
\begin{tabular}{l
  S[table-format=2.2] S[table-format=+2.1]
  S[table-format=2.2] S[table-format=+2.1]
  @{\hspace{1.5em}}
  S[table-format=2.2] S[table-format=+2.1]
  S[table-format=2.2] S[table-format=+2.1]}
\toprule
 & \multicolumn{4}{c}{$\mu_0 = Q$} & \multicolumn{4}{c}{$\mu_0 = H_T/2$} \\
\cmidrule(lr){2-5}\cmidrule(lr){6-9}
 & \multicolumn{2}{c}{NLO$_{\text{QCD}}$} & \multicolumn{2}{c}{aNNLO$_{\text{QCD}}$}
 & \multicolumn{2}{c}{NLO$_{\text{QCD}}$} & \multicolumn{2}{c}{aNNLO$_{\text{QCD}}$} \\
\cmidrule(lr){2-3}\cmidrule(lr){4-5}\cmidrule(lr){6-7}\cmidrule(lr){8-9}
Mass scheme & {$\sigma$ [fb]} & {$\delta$ [\%]} & {$\sigma$ [fb]} & {$\delta$ [\%]}
            & {$\sigma$ [fb]} & {$\delta$ [\%]} & {$\sigma$ [fb]} & {$\delta$ [\%]} \\
\midrule
Pole                                                 &  7.10 & {--}  &  9.56 & {--}  & 11.09 & {--}  & 11.44 & {--} \\
\addlinespace[0.3em]
$\overline{\mathrm{MS}}$, $\mu_m = \overline{m}_t/2$ &  7.10 & 0.0  &  9.61 & +0.6  & 11.13 & +0.3  & 11.57 & +1.2 \\
$\overline{\mathrm{MS}}$, $\mu_m = \overline{m}_t$   &  9.23 & +30.0 & 11.07 & +15.8 & 13.95 & +25.8 & 11.85 & +3.6 \\
$\overline{\mathrm{MS}}$, $\mu_m = 2\overline{m}_t$  & 11.41 & +60.7 & 11.78 & +23.3 & 16.43 & +48.2 & 10.33 & -9.7 \\
\bottomrule
\end{tabular}
\caption{\it Predictions for the total cross section $\sigma$ of the $pp\rightarrow\ftop$ process
at NLO$_{\text{QCD}}$ and aNNLO$_{\text{QCD}}$ at the LHC with $\sqrt{s}=13.6$~TeV, for the central
scale choices $\mu_0=Q$ and $\mu_0=H_T/2$, using the PDF4LHC21\_40\_pdfas PDF set, in the pole and
\MSbar{} mass renormalisation schemes. The relative difference to the pole scheme is
$\delta = (\sigma^{\overline{\mathrm{MS}}}-\sigma^{\mathrm{pole}})/\sigma^{\mathrm{pole}}$.
These predictions are used to construct the envelopes from which the mass-scheme uncertainties are estimated.}
\label{tab:mass-scheme-central-13p6TeV}
\end{table}

In Tab.~\ref{tab:nnll-aNNLO-13p6TeV}, we assess how well the soft-gluon corrections truncated at relative $\mathcal{O}(\alpha_s^2)$ reproduce the full NLO+NNLL prediction.
%===========================================================
% Table aNNLO vs NLO+NNLL
%===========================================================
\begin{table}[t]
\centering
\renewcommand{\arraystretch}{1.35}
\setlength{\tabcolsep}{10pt}
\begin{tabular}{c @ {\hspace{1em}} ccc}
\toprule
$\mu_0$ & {\small aNNLO [fb]} & {\small $\mathrm{NLO}+\mathrm{NNLL}$ [fb]} & {\small ratio} \\
\midrule
$Q$ & $10.50^{+23.1\%}_{-18.3\%}$ & $11.83^{+21.0\%}_{-17.2\%}$ & $0.89$ \\
$Q/2$ & $11.81^{+22.7\%}_{-18.2\%}$ & $12.18^{+21.6\%}_{-17.4\%}$ & $0.97$ \\
$H_T/2$ & $12.44^{+22.3\%}_{-18.0\%}$ & $12.39^{+22.2\%}_{-17.6\%}$ & $1.00$ \\
$M/2$ & $12.44^{+23.7\%}_{-24.3\%}$ & $12.76^{+24.3\%}_{-18.3\%}$ & $0.97$ \\
\bottomrule
\end{tabular}
\caption{\it Predictions for the total cross section for the $pp \rightarrow \ftop$ process at aNNLO and NLO+NNLL, using different scale choices and the PDF4LHC21\_40\_pdfas PDF set.
Results are obtained for 13.6 TeV.
Reported are the scale uncertainties, as well as the ratio $ \sigma^{\mathrm{aNNLO}}/\sigma^{\mathrm{NLO}+\mathrm{NNLL}}$.}
\label{tab:nnll-aNNLO-13p6TeV}
\end{table}

In Tab.~\ref{tab:xsec_uncertainties_13TeV}, we provide a breakdown of the theoretical uncertainties at NLO and NLO+NNLL for the two central scale choices $\mu_0=Q$ and $\mu_0=H_T/2$, complementing the results presented in Sec.~\ref{sec:comparison} for the centre-of-mass energy of $13$~TeV.
\begin{table}[t]
    \centering
    \renewcommand{\arraystretch}{1.2}
    \setlength{\tabcolsep}{10pt}
    \begin{tabular}{lcccc}
        \toprule
        & \multicolumn{2}{c}{$\mu_0 = Q$}
        & \multicolumn{2}{c}{$\mu_0 = H_T/2$} \\
        \cmidrule(lr){2-3}
        \cmidrule(lr){4-5}
        & NLO & NLO+NNLL & NLO & NLO+NNLL \\
        \midrule
        $\bm{\sigma_{t\bar{t}t\bar{t}}}$ \textbf{[fb]} & $\mathbf{6.79}$ & $\mathbf{10.00}$ & $\mathbf{10.20}$ & $\mathbf{10.49}$ \\
        \midrule
        \multicolumn{5}{l}{\textit{Individual uncertainties}} \\
        \quad Scale & ${}^{+30.8\%}_{-23.2\%}$ & ${}^{+21.0\%}_{-17.2\%}$ & ${}^{+29.2\%}_{-23.7\%}$ & ${}^{+22.3\%}_{-17.6\%}$ \\ \addlinespace
        \quad PDF & ${}^{+5.5\%}_{-5.5\%}$ & ${}^{+5.1\%}_{-5.1\%}$ & ${}^{+5.8\%}_{-5.8\%}$ & ${}^{+5.8\%}_{-5.8\%}$ \\ \addlinespace
        \quad $\alpha_s$ & ${}^{+3.5\%}_{-3.5\%}$ & ${}^{+4.1\%}_{-4.1\%}$ & ${}^{+3.6\%}_{-3.6\%}$ & ${}^{+3.6\%}_{-3.6\%}$ \\ \addlinespace
        \quad $m_t$ value & ${}^{+3.1\%}_{-3.3\%}$ & ${}^{+3.8\%}_{-3.2\%}$ & ${}^{+3.4\%}_{-3.4\%}$ & ${}^{+3.5\%}_{-3.3\%}$ \\ \addlinespace
        \quad $m_t$ ren. scheme & ${}^{+61.1\%}_{-0.1\%}$ & ${}^{+23.1\%}_{-0.0\%}$ & ${}^{+48.4\%}_{-0.0\%}$ & ${}^{+3.9\%}_{-9.8\%}$ \\ \addlinespace
        \quad Resummation & -- & ${}^{+4.7\%}_{-13.1\%}$ & -- & ${}^{+7.7\%}_{-8.1\%}$ \\
        \midrule
        \multicolumn{5}{l}{\textit{Total uncertainty}} \\
        \quad \textbf{Quadrature} & $\bm{{}^{+68.8\%}_{-24.3\%}}$ & $\bm{{}^{+32.5\%}_{-22.8\%}}$ & $\bm{{}^{+57.0\%}_{-24.9\%}}$ & $\bm{{}^{+25.1\%}_{-23.0\%}}$ \\ \addlinespace
        \quad \textbf{Conservative} & $\bm{{}^{+92.1\%}_{-24.4\%}}$ & $\bm{{}^{+45.0\%}_{-22.8\%}}$ & $\bm{{}^{+78.0\%}_{-24.9\%}}$ & $\bm{{}^{+28.3\%}_{-29.5\%}}$ \\
        \bottomrule
    \end{tabular}
    \caption{\textit{Predictions for the total cross section at NLO and NLO+NNLL accuracy at $\sqrt{S}=13$~TeV for the two central-scale choices $\mu_0=Q$ and $\mu_0=H_T/2$.
    The PDF4LHC21\_40\_pdfas PDF set is used.
    The central values are given together with the corresponding individual theoretical uncertainties and their combinations.}}
    \label{tab:xsec_uncertainties_13TeV}
\end{table}

Finally, in Tab.~\ref{tab:nllp-nnll-scale-spread} we provide the numerical values corresponding to the plot of Fig.~\ref{fig:tot_xs_various_acc}.
\begin{table}[t]
\centering
\renewcommand{\arraystretch}{1.35}
\begin{tabular}{ccccc}
\toprule
$\mu_0$ & {\small $\mathrm{NLO}$ [fb]} & {\small $\mathrm{NLO+NLL}$ [fb]} & {\small $\mathrm{NLO+NLL}^{\prime}$ [fb]} & {\small $\mathrm{NLO+NNLL}$ [fb]} \\
\midrule
$Q$ & $8.04^{+30.6\%}_{-23.1\%}$ & $8.91^{+23.5\%}_{-18.2\%}$ & $11.83^{+22.6\%}_{-18.2\%}$ & $11.83^{+21.0\%}_{-17.2\%}$ \\
$Q/2$ & $10.50^{+29.9\%}_{-23.4\%}$ & $10.91^{+27.6\%}_{-18.3\%}$ & $12.39^{+19.8\%}_{-16.9\%}$ & $12.18^{+21.6\%}_{-17.4\%}$ \\
$H_T/2$ & $12.09^{+29.1\%}_{-23.6\%}$ & $12.29^{+31.0\%}_{-19.8\%}$ & $12.66^{+18.0\%}_{-16.0\%}$ & $12.39^{+22.2\%}_{-17.6\%}$ \\
$M/2$ & $14.26^{+22.8\%}_{-22.4\%}$ & $14.79^{+38.4\%}_{-22.6\%}$ & $12.81^{+15.2\%}_{-14.6\%}$ & $12.76^{+24.3\%}_{-18.3\%}$ \\
\midrule
Spread & $77.3\%$ & $65.9\%$ & $8.3\%$ & $7.9\%$ \\
\bottomrule
\end{tabular}
\caption{\it Predictions for the total cross section for the $pp \rightarrow \ftop$ process at several levels of accuracy, using different scale choices and the PDF4LHC21\_40\_pdfas PDF set.
Results are obtained for 13.6 TeV.
Reported are the scale uncertainties, as well as the spread of the central values at each level of accuracy.}
\label{tab:nllp-nnll-scale-spread}
\end{table}

% =============================================
%
\bibliography{References} 
%
% =============================================

\bibliographystyle{JHEP}

\end{document}